# Open-wave: open-source wave-CAIPI for highly accelerated multi-contrast neuroimaging

Yiyun Dong[1,2], Xingwang Yong[1,2], Yuting Chen[1,2,3], Haotian Hong[1,2], Unay Dorken Gallastegi[1,2], Qiang Liu[4,5], Jinho Joo[1,2,6], Yohan Jun[7], Patricia E. Grant[1,8], Borjan Gagoski[1,8*], Berkin Bilgic[1,2*]

[1]Department of Radiology, Harvard Medical School, Boston, Massachusetts, USA
[2]Athinoula A. Martinos Center for Biomedical Imaging, Massachusetts General Hospital, Charlestown, Massachusetts, USA
[3]State Key Laboratory of Extreme Photonics and Instrumentation, College of Optical Science and Engineering, Zhejiang University, Hangzhou, China
[4]Department of Psychiatry, Brigham and Women’s Hospital, Harvard Medical School, Boston, Massachusetts, USA
[5]College of Engineering, Northeastern University, Boston, Massachusetts, USA
[6]School of Electrical and Electronic Engineering, Yonsei University, Seoul, Republic of Korea
[7]Department of Convergence Medicine, Korea University College of Medicine, Seoul, Republic of Korea
[8]Fetal-Neonatal Neuroimaging and Developmental Science Center, Boston Children's Hospital, Boston, MA, USA

*These authors jointly supervised this work.

Address for correspondence:
Yiyun Dong, PhD, ydong12@mgh.harvard.edu
Building 75, 13th Street, Charlestown, MA 02129, USA

## Abstract

**Purpose:** To develop an open-source Pulseq implementation of wave-CAIPI sequences, spanning magnetization-prepared rapid gradient echo (MPRAGE), flow-compensated multi-echo gradient-recalled echo (ME-GRE), and simultaneous-multislice turbo spin echo (SMS-TSE), with integrated trajectory calibration and a common reconstruction framework, and to evaluate its performance at high acceleration.

**Methods:** Wave-encoded sequences were implemented in Pulseq with integrated projection-based calibration of the experimental wave point-spread function (PSF). At 3T, wave and Cartesian encodings were compared across accelerations using g-factor and image-fidelity metrics. Prospective high-acceleration acquisitions, representative multi-contrast clinical examinations, and high-resolution 7T imaging were additionally evaluated.

**Results:** Wave encoding reduced noise amplification and reconstruction error across all three sequence families. At 3T, wave encoding reduced normalized root-mean-square error (NRMSE) by up to 2.7-fold, increased structural similarity index (SSIM) by up to 33%, and lowered mean g-factor by up to 2.4-fold; prospective imaging was demonstrated at $R = 12$ for MPRAGE and GRE and $R = 8$ for SMS-TSE. At 7T, rapid 0.55-mm isotropic MPRAGE and 0.45-mm isotropic GRE were demonstrated with derived susceptibility maps.

**Conclusion:** Open-wave provides reusable open-source wave-CAIPI implementations across multiple neuroimaging sequence families. The results demonstrate improved conditioning and image fidelity at high acceleration while supporting practical 3T deployment and mesoscale 7T imaging.

# 1. Introduction

Wave-controlled aliasing in parallel imaging (wave-CAIPI) uses sinusoidal gradients during the readout to spread aliased voxels across three spatial dimensions [1]. This reduces parallel-imaging noise amplification and preserves image quality at high acceleration. Wave-CAIPI has since been extended to multiple contrasts and sequence families [2,3]. Access to wave-CAIPI implementations, however, remains sequence-dependent. On Siemens systems, wave-CAIPI susceptibility-weighted imaging (wave-SWI) is commercially available [4], while work in progress implementations have been developed for wave-magnetization-prepared rapid gradient echo (wave-MPRAGE), $T_2$-weighted SPACE, and SPACE-FLAIR [5]. Wave-encoded simultaneous-multislice (SMS)/rapid acquisition with relaxation enhancement turbo spin echo (RARE-TSE) has remained primarily a research implementation [3]. Access to wave-encoded neuroimaging therefore remains limited across commonly used pulseq sequences, and is confined to a single vendor.

Pulseq provides an open, hardware-independent framework for defining RF, gradient, ADC, and timing events within a vendor-neutral sequence-programming environment [6], enabling sequence logic to be distributed for reuse and reproducibility. Open-source wave-encoded sequence implementations exist for gradient echo (GRE) imaging [7,8], but their scope, sequence coverage, and associated calibration and reconstruction workflows vary across implementations. Reproducible wave-CAIPI imaging critically depends on accurate calibration of the wave-encoding trajectory, coil-sensitivity estimation, and reconstruction that models the wave encoding.

This work presents Open-wave, an open-source Pulseq implementation of wave-CAIPI spanning MPRAGE, flow-compensated ME-GRE, and simultaneous-multislice TSE (SMS-TSE). The framework incorporates

1. scan-time-efficient MPRAGE k-space sampling reordering,
2. all-axis first-order flow compensation in ME-GRE,
3. blipped-CAIPI wave-SMS-TSE,
4. a data-driven wave-trajectory/point-spread function (PSF) calibration workflow, and
5. optional region-optimized virtual (ROVir) coil compression for artifact suppression [9,10].

Encoding performance is evaluated at 3T against Cartesian acquisitions with matched spatial resolutions and acceleration factors. Prospective high-acceleration imaging and representative multi-contrast clinical deployment are demonstrated, and the framework is further extended to mesoscale 7T MPRAGE and ME-GRE with derived susceptibility maps.

Open-wave sequence-generation, calibration, and reconstruction code is publicly available in the following repositories:

Wave-MPRAGE: https://github.com/HarmonizedMRI/wave-mprage

Wave-GRE: https://github.com/HarmonizedMRI/wave-gre-flow-comp

Wave-SMS-TSE: https://github.com/HarmonizedMRI/wave-tse

# 2. Methods

## 2.1 Study design and MRI systems

Research imaging was performed on a 3T MAGNETOM Prisma Fit (Siemens Healthineers, syngo MR XA30) with a product 64-channel head/neck receive coil and on a 7T MAGNETOM Terra.X (Siemens Healthineers, syngo MR XA60) with a product 8Tx/32Rx head coil. At 7T, one volunteer underwent 0.55-mm wave-MPRAGE, and a second volunteer underwent wave-GRE / Quantitative Susceptibility Mapping (QSM). Representative clinical examinations were acquired on 3T MAGNETOM Vida or Skyra systems (syngo MR XA60) with 64-channel head/neck receive coils.

All research and clinical imaging were performed under institutional review board approval, with written informed consent.

## 2.2 Open-wave sequence implementation

Sequences were generated with the MATLAB Pulseq framework [6]. In wave-CAIPI, sinusoidal gradients played during the readout spread each undersampled phase-encoding line along the readout in a position-dependent manner. Sine and cosine gradients on the two phase-encoding axes generate the corkscrew trajectory shown in Fig. 1A. The nominal wave trajectory and PSF used for reconstruction were generated from the gradient waveforms and ADC timing encoded in each .seq file.

Wave-CAIPI encoding is incorporated into MPRAGE, ME-GRE, and SMS-TSE (Fig. 1, Fig. S1). Key 3T acquisition parameters are summarized in Table S1.

Wave-MPRAGE uses a segmented $k_y$-$k_z$ ordering adapted from the MPRAGE reordering strategy done by Polak et al. [2] to preserve the user-specified echo-train length (Supporting Information S2, Fig. S2). With conventional MPRAGE ordering, partition acceleration $R_z$ shortens the readout train and reduces $T_1$-related blurring but does not proportionally reduce the overall scan time. The reordered scheme interleaves multiple undersampled $k_y$ planes within each inversion-recovery readout train, allowing both $R_y$ and $R_z$ to contribute to scan-time reduction while preserving the prescribed echo-train length and the timing of central k-space near inversion time (TI).

Wave-GRE incorporates full first-order flow compensation along the readout, phase-encoding, and partition-encoding axes at all echoes, including moments contributed by the wave gradients (Supporting Information S3, Fig. S3).

Wave-SMS-TSE combines multiband factor 2 (MB2) excitation/refocusing, blipped-CAIPI, and wave readout encoding (Supporting Information S4, Fig. S4). For the reduced refocusing angle $\beta$, the first refocusing pulse is set to $90^\circ + \beta/2$, followed by $\beta$ pulses, to increase signal and reduce the transient modulation at the beginning of the echo train [11].

The MPRAGE and GRE protocols used 10 wave cycles at 10 mT/m over a 5.0-ms readout, whereas SMS-TSE used 20 cycles at a realized amplitude of 7.35 mT/m over its longer 6.6-ms readout. The longer readout permits a higher cycle count within gradient slew-rate limits. Increasing the number of cycles reduces the mixing of wave-encoded data acquired at different signal levels along the echo train and can thereby mitigate relaxation-related blurring [2]. Readout oversampling factors were 4 for wave-MPRAGE and wave-GRE and 3 for wave-SMS-TSE (Table S1). Additional sequence-specific implementation details are provided in the Supporting Information.

## 2.3 Wave-CAIPI trajectory calibration and reconstruction

Wave-CAIPI reconstruction is sensitive to trajectory inaccuracy caused by gradient delays, eddy currents, and other system imperfections [9]. Therefore, each Open-wave sequence includes an integrated fast low-angle shot (FLASH) calibration module. The calibration acquires wave-off/wave-on projections for each wave-gradient axis together with autocalibration data for coil-sensitivity estimation (Fig. S1). For the evaluated protocols, the integrated PSF and sensitivity calibration modules extended the overall scan time by 15.1 s for MPRAGE, 15.4 s for GRE, and 18.70 s for SMS-TSE.

For each wave-gradient axis, the measured PSF phase was obtained from the wave-on/wave-off projection phase difference after coil combination. For small deviations from the nominal wave encoding trajectories, the PSF phase deviation can be approximated to first order in spatial position as

$$\Delta\varphi(k_x,y,z) = a(k_x)y + b(k_x)z + c(k_x) (1)$$

where $y$ and $z$ are dimensionless coordinates normalized by the corresponding FOV (for example, $y = y_{phys}/FOV_y$). The basis of this spatial model is described in Supporting Information S5. At each $k_x$, the PSF phase deviation was estimated over position using a linear fit. Individual phase deviation samples $\Delta\varphi(k_x,y,z)$ showing large local phase variance across neighbor spatial locations of $(y,z)$ were excluded from the fit, as detailed in Supporting Information S5. Repeating the spatial fit across $k_x$ yielded the coefficient trajectories $a(k_x)$, $b(k_x)$, and $c(k_x)$. These coefficient trajectories were then post-processed along $k_x$ either using a 9-sample moving average (local smoothing) or by fitting each coefficient to a separate wave-gradient imperfection model $A\sin(\omega k_x + \phi) + C_1 k_x + C_2$ over a selected readout interval (Supporting Information S5, Fig. S5). The wave-gradient imperfection model was used for the all 3T scans, whereas local smoothing was retained for the 7T MPRAGE/GRE data because it better represented the measured coefficient trajectories.

Wave-encoded data from MPRAGE, GRE, and SMS-TSE were reconstructed with a common wave-SENSE formulation, based on sensitivity encoding (SENSE), using reconstruction code written in Python. BART-based reconstruction implementations are also provided [12]. For the 3D sequences, the forward model is given by

$$y = MF_{yz}PF_x(2)$$

where S is the coil-sensitivity operator, Z pads the readout to the wave-oversampled FOV, P is the calibrated PSF, and M is the sampling mask. For SMS-TSE, the forward model is given by

$$y = M\sum_b D_b F_y P_b F_x S_b x_b(3)$$

where b indexes the simultaneously excited bands and $D_b$ represents the band-specific blipped-CAIPI phase modulation. The reconstructed images were subsequently cropped to the nominal FOV. ESPIRiT maps were estimated from calibration data [13]. SVD-based coil compression was used by default. ROVir-based coil compression was used when shoulder signals outside the prescribed imaging support region produced wave-encoding voxel-spreading artifacts in MPRAGE data with non-selective excitation. This behavior and its suppression are characterized in (Supporting Information S8, Fig. S8) [10].

Research-volunteer reconstructions used no regularization ($\lambda = 0$) when evaluating encoding performance. The reconstruction framework supports optional regularization with user-selected schemes and strengths through BART. Wavelet L1 regularization was evaluated for MPRAGE, GRE, and SMS-TSE, with the results reported in Supporting Information S6 and Fig. S6. Clinical reconstructions used fixed weights across examinations (MPRAGE $\lambda$ = 0.045, GRE $\lambda$ = 0.015), selected from regularization-parameter sweeps on volunteer data. The parameter-selection procedure is described in Supporting Information S6.

All reconstructions were performed with GPU acceleration. Representative 3T production runs required approximately 10-12 min for the 3D wave-MPRAGE and wave-GRE reconstruction workflows and approximately 5 min for the wave-SMS-TSE reconstruction workflow.

## 2.4 Controlled 3T validation

To evaluate the encoding benefit of wave-CAIPI, matched wave-encoded and Cartesian datasets were compared over increasing acceleration using g-factor, normalized root-mean-square error (NRMSE), and structural similarity index (SSIM). Retrospective test datasets were generated from fully sampled acquisitions. For MPRAGE and GRE, fully sampled wave-encoded and Cartesian acquisitions were retrospectively undersampled at R = 3, 6, 9, and 12 using matched $\mathrm{R}_y \times \mathrm{R}_z$ sampling patterns, with each encoding evaluated against its own fully sampled reference. GRE echoes were combined by root-sum-of-squares. For SMS-TSE, a fully sampled single-band acquisition served as the common reference. MB2 data were synthesized from measured slice pairs and evaluated at total accelerations of R = 2, 4, 6, and 8.

NRMSE and SSIM were evaluated within the brain mask. g-factor maps were calculated from the corresponding encoding models and sensitivity maps and summarized over the 3D brain mask [14]. Brain masks were generated with SynthStrip [15]. The N4 bias field estimated from the fully sampled Cartesian reference was applied before metric calculation to correct low-frequency intensity nonuniformity [16].

Prospective high-acceleration acquisitions were additionally obtained for all three sequence families (Supporting Information S7, Fig. S7).

### 2.5 Representative clinical and 7T imaging

Three representative clinical examinations were used to illustrate multi-contrast deployment (Fig. 4). Each included pre- and post-contrast wave-MPRAGE, and a single-echo flow-compensated wave-GRE acquisition. The clinical examinations were acquired at R = 3. The acquired data were retrospectively undersampled to $\mathrm{R}_y \times \mathrm{R}_z = 3 \times 3$.

For the MPRAGE reconstructions, ROVir-based compression was used for Cases 2 and 3 to suppress shoulder signals outside the prescribed imaging support that otherwise produced wave-encoding artifacts (Supporting Information S8, Fig. S8). SVD-based coil compression was retained for Case 1, in which this artifact was not observed.

SWI was generated from wave-GRE using in-plane homodyne filtering, a fourth-power phase mask, and a 10-mm minimum-intensity projection [17]. The estimated prospective acquisition times at R = $3 \times 3$ were 1:10-1:27 for MPRAGE and 1:24 for wave-GRE.

At 7T, wave-MPRAGE was acquired at 0.55-mm isotropic resolution and R = 9 in 3:03 including calibration (Fig. 5A). Dual-echo wave-GRE was acquired at 0.45-mm isotropic resolution, R = 12, $\mathrm{TE}_1/\mathrm{TE}_2$ = 8.78/19.78 ms, and TR = 30 ms in 8:47 (Fig. 5B). For QSM [18], phase was unwrapped using a Laplacian approach and background fields were removed with V-SHARP [19]. The two echoes were combined using $T_2^*$-weighted averaging, and susceptibility was estimated using nonlinear dipole inversion (NDI) [20] (Fig. 5C).

## 3. Results

### 3.1 Wave-CAIPI trajectory calibration

The measured PSF showed systematic deviations from the nominal trajectory that were captured by the fitted phase model (Fig. 2). In the selected 3T GRE case shown in Fig. 2C, trajectory deviation was 1.1% of the nominal wave amplitude on Gy and 1.8% on Gz. The resulting calibrated-to-nominal PSF phase difference was 0.41 rad RMS, with a maximum of 1.26 rad. Reconstructing the same R = 12 GRE data with the calibrated PSF suppressed the residual wave-encoding artifacts seen with the nominal PSF (Fig. 2C).

### 3.2 High-acceleration encoding performance

Wave encoding reduced noise amplification and reconstruction error across all three sequence families (Fig. 3). At the highest tested acceleration, mean g-factor decreased from 2.85 to 1.30 for MPRAGE at R = 12, from 3.30 to 1.40 for GRE at R = 12, and from 1.44 to 1.19 for SMS-TSE at R = 8. Maximum g-factor decreased from 12.09 to 1.88, 25.65 to 2.24, and 24.69 to 1.70, respectively.

At R = 12, wave encoding reduced MPRAGE NRMSE from 0.282 to 0.105 and increased SSIM from 0.622 to 0.825. For combined-echo GRE, NRMSE decreased from 0.095 to 0.046 and SSIM increased from 0.706 to 0.874. At R = 8 for SMS-TSE, NRMSE decreased from 0.097 to 0.074 and SSIM increased from 0.846 to 0.891. Wave encoding had lower NRMSE and higher SSIM at every tested acceleration. The effects of optional regularization and prospective high-acceleration examples are reported in Supporting Information S6-S7.

### 3.3 Representative clinical deployment

Pre-/post-contrast MPRAGE, and SWI were reconstructed in three representative pediatric clinical MRI examinations using fixed per-sequence regularization weights and shared reconstruction settings (Fig. 4). The cases included patients with: a) right mesial temporal cavernoma (Case 1); b) refractory focal/temporal lobe epilepsy due to anti-GAD65 autoimmune encephalitis (Case 2), and c) stable postoperative changes following treatment of a left supratentorial anaplastic ependymoma (Case 3). The displayed R = 9 images were generated retrospectively from R = 3 acquisitions, with estimated prospective acquisition times of 1:10-1:27 for MPRAGE and 1:24 for GRE.

### 3.4 High-resolution imaging at 7T

Wave-MPRAGE produced 0.55-mm isotropic images at R = 9 in 3:03 min (Fig. 5A). Wave-GRE produced 0.45-mm isotropic dual-echo images at R = 12 in 8:47 min, with QSM derived from the same acquisition (Fig. 5B,C).

## 4. Discussion

Open-wave provides wave-CAIPI implementations across the three sequences, together with integrated calibration and reconstruction tools. Its value is reflected in the encoding benefit of wave-CAIPI at high acceleration, and the reproducibility supported by an open implementation spanning multiple sequence types and imaging settings.

The controlled 3T experiments establish the encoding benefit of wave-CAIPI across three sequence families. Compared with matched Cartesian encoding, wave encoding consistently reduced g-factor penalty and reconstruction error, with the difference becoming more pronounced as acceleration increased. The primary comparison used no regularization so that the observed difference reflected the encoding rather than regularization-parameter tuning. Regularization improved both Cartesian and wave-encoded reconstructions (Fig. S6), while wave encoding retained lower reconstruction error, indicating that improved encoding and reconstruction priors provide complementary gains. The improved conditioning of wave encoding therefore extends the practical acceleration range relative to Cartesian encoding while limiting the associated SNR penalty. At fixed spatial resolution and image quality, this extended acceleration range can be used to shorten acquisitions.

At 3T, the acceleration benefit of wave encoding is illustrated by the representative multi-contrast protocol. Combining pre- and post-contrast MPRAGE with GRE/SWI at the R = 9 geometry gives an aggregate acquisition time of around 4 min for the three sequences. Shorter acquisitions reduce the sensitivity to motion, which is particularly relevant for pediatric and motion-prone examinations.

At 7T, the same acceleration benefit is leveraged to achieve finer spatial resolution within tolerable scan times. Open-wave enabled 0.55-mm isotropic MPRAGE in 3:03 and 0.45-mm isotropic GRE in 8:47 with derived QSM. These examples illustrate mesoscale imaging while keeping individual acquisitions within several minutes. Thus, the acceleration benefit of wave encoding can be distributed among SNR preservation, spatial resolution, and acquisition time according to the application.

Beyond the encoding benefit itself, Open-wave addresses several practical requirements for reproducible deployment. The framework contains integrated wave-trajectory calibration to estimate the executed PSF within the same sequence, with suppression of residual wave-encoding artifacts demonstrated in Fig. 2. The framework also incorporates sequence-specific constraints: MPRAGE preserves its segmented inversion-recovery ordering, GRE maintains full first-order flow compensation at all echoes to reduce flow artifacts, and SMS-TSE integrates multiband excitation and blipped-CAIPI encoding (Supporting Information S2-S4).

The framework was also evaluated in representative pediatric clinical examinations to assess its use under practical imaging conditions. Fixed per-sequence regularization weights and shared reconstruction settings were applied across examinations without case-specific tuning. To address shoulder signals outside the prescribed imaging support in non-selective excitations, which can generate wave-spreading artifacts, ROVir was incorporated into the reconstruction and suppressed this interference while preserving most of the brain signals (Fig. S8). These examples demonstrate that the released calibration and reconstruction workflow can accommodate both routine reconstruction and practical sources interference.

Several practical considerations remain. Wave encoding can amplify sequence-specific sources of artifact: uncompensated flow signals can produce flow-related wave-encoding artifacts in GRE, while peripheral signals outside the prescribed imaging support can cause wave-encoding artifacts into the reconstructed FOV, motivating the flow-compensation and ROVir strategies used here, respectively. Wave-SENSE reconstruction increases memory requirements and computational cost per iteration because of the expanded readout dimension and repeated application of the wave-encoding model. GPU acceleration was used throughout this study to mitigate this burden. Wave-gradient amplitude, slew rate, and oscillation frequency must be selected within hardware and PNS limits and with attention to system-specific mechanical resonances that can increase acoustic noise and gradient oscillations. Because Pulseq sequences need to be generated before execution, protocol parameters cannot currently be adjusted interactively at the scanner console without regenerating the sequence file. The present implementation was evaluated on Siemens systems; cross-vendor execution remains to be established.

## 5. Conclusion

Open-wave provides publicly available Pulseq implementations of wave-CAIPI for MPRAGE, flow-compensated ME-GRE, and SMS-TSE within a common trajectory-calibration and reconstruction framework. The current implementation establishes a basis for extension to additional sequence families, including variable-flip-angle 3D TSE/SPACE. The released sequence-generation, calibration, and reconstruction components support broader evaluation, reuse, and extension of Wave-CAIPI.

## 6. Acknowledgements

This work was supported by research grants NIH R01EB034757, R01 EB028797, R01 EB032378, P41 EB030006, S10 OD036263, and the NVIDIA Corporation for computing support.

# Figure Captions

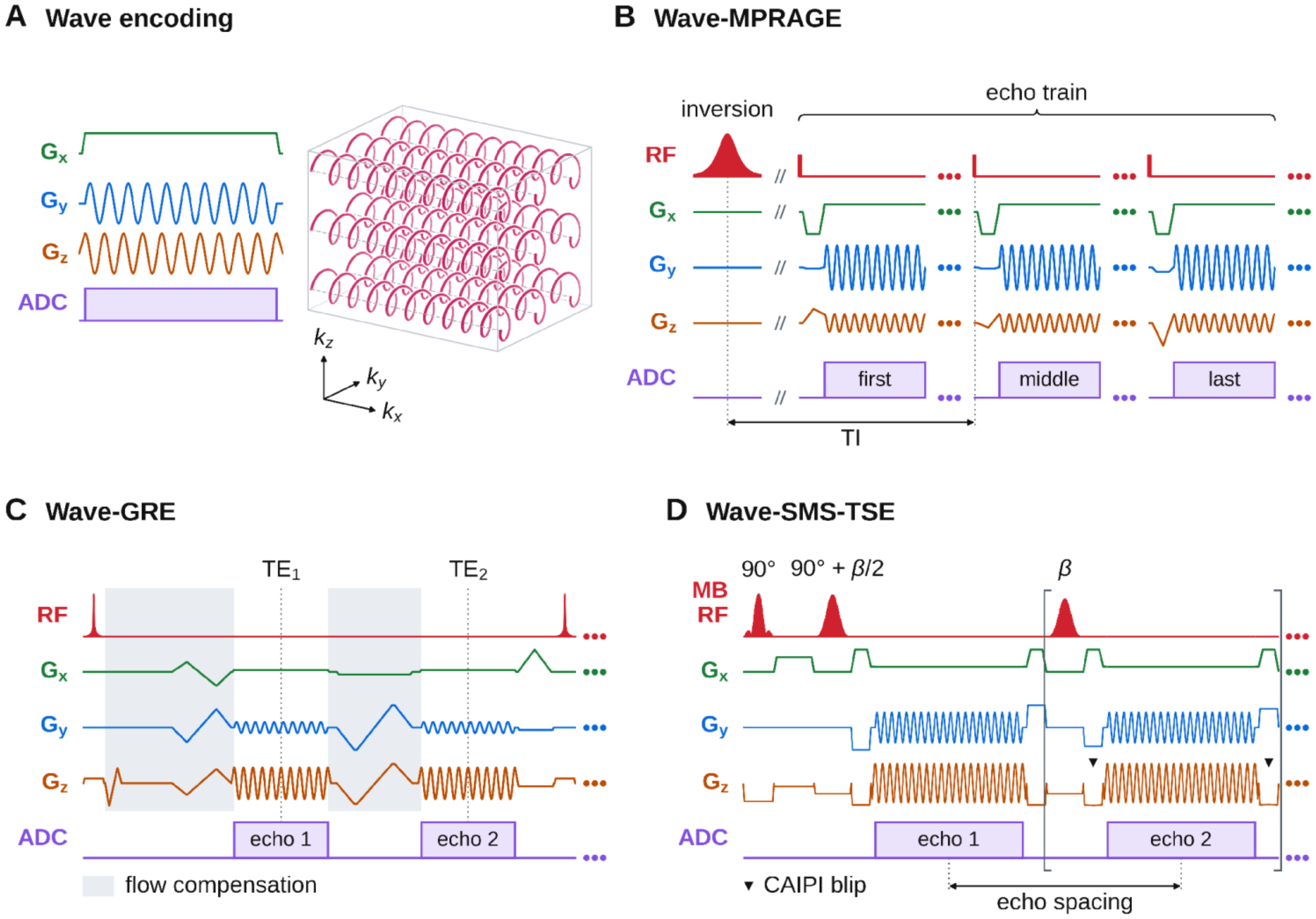

**Figure 1.** Open-wave encoding and sequence implementations. (A) Sinusoidal wave gradients during the readout generate a corkscrew k-space trajectory. (B) Wave-MPRAGE. (C) Wave-GRE with full first-order flow compensation along all axes. Shaded intervals indicate the flow-compensation modules. (D) Wave-SMS-TSE combining multiband excitation/refocusing, blipped-CAIPI, and wave readout encoding.

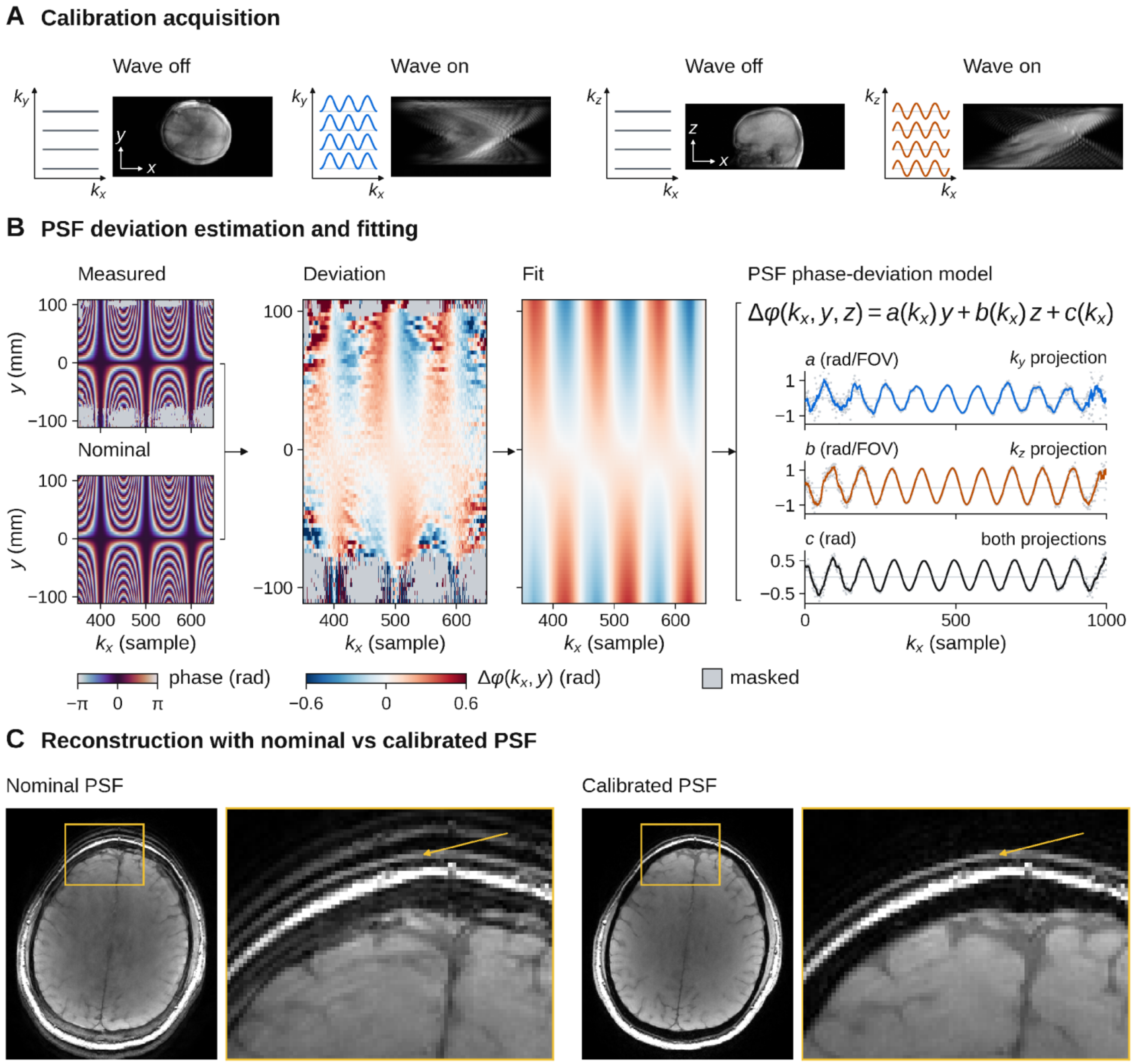

**Figure 2.** Wave-CAIPI trajectory (PSF) calibration. (A) Integrated FLASH calibration acquires wave-off/wave-on projection pairs for the two wave-gradient axes. (B) Measured and nominal PSF phase, their phase deviation and the fitted PSF correction using the given coefficient model. Gray samples indicate $\Delta\varphi$ measurements excluded from coefficient estimation due to large local phase variance. (C) Reconstruction of the same $R = 12$ wave-GRE data using the nominal or calibrated PSF. Arrows indicate residual wave-encoding artifacts suppressed by calibration.

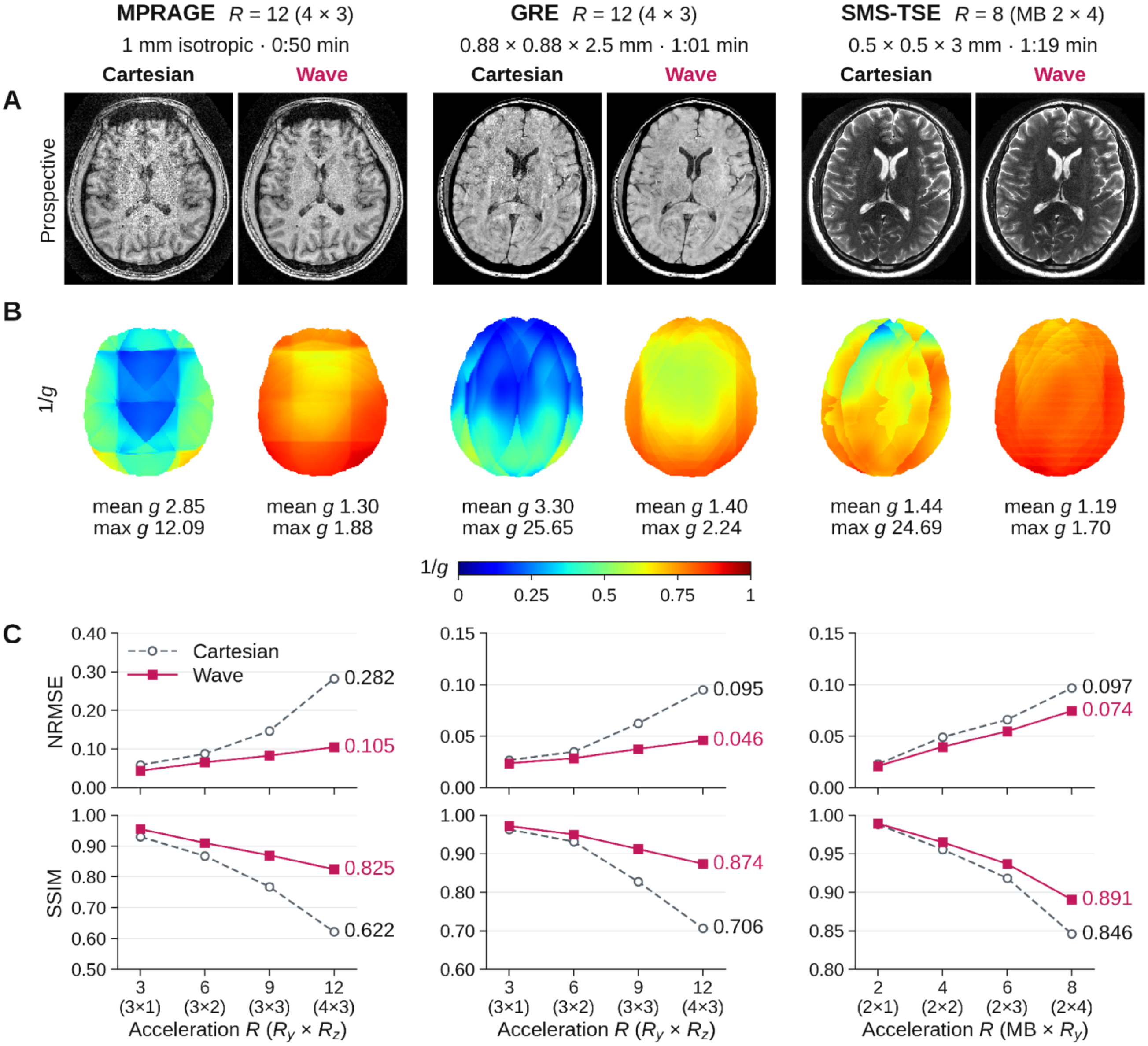

**Figure 3.** Controlled comparison of wave and Cartesian encoding at 3T. All reconstructions are unregularized ($\lambda = 0$). (A) Images at the highest tested acceleration and absolute error relative to the corresponding fully sampled reference. Error maps are multiplied by the displayed factor. (B) g-factor maps. (C) NRMSE and SSIM versus acceleration for MPRAGE, GRE, and SMS-TSE.

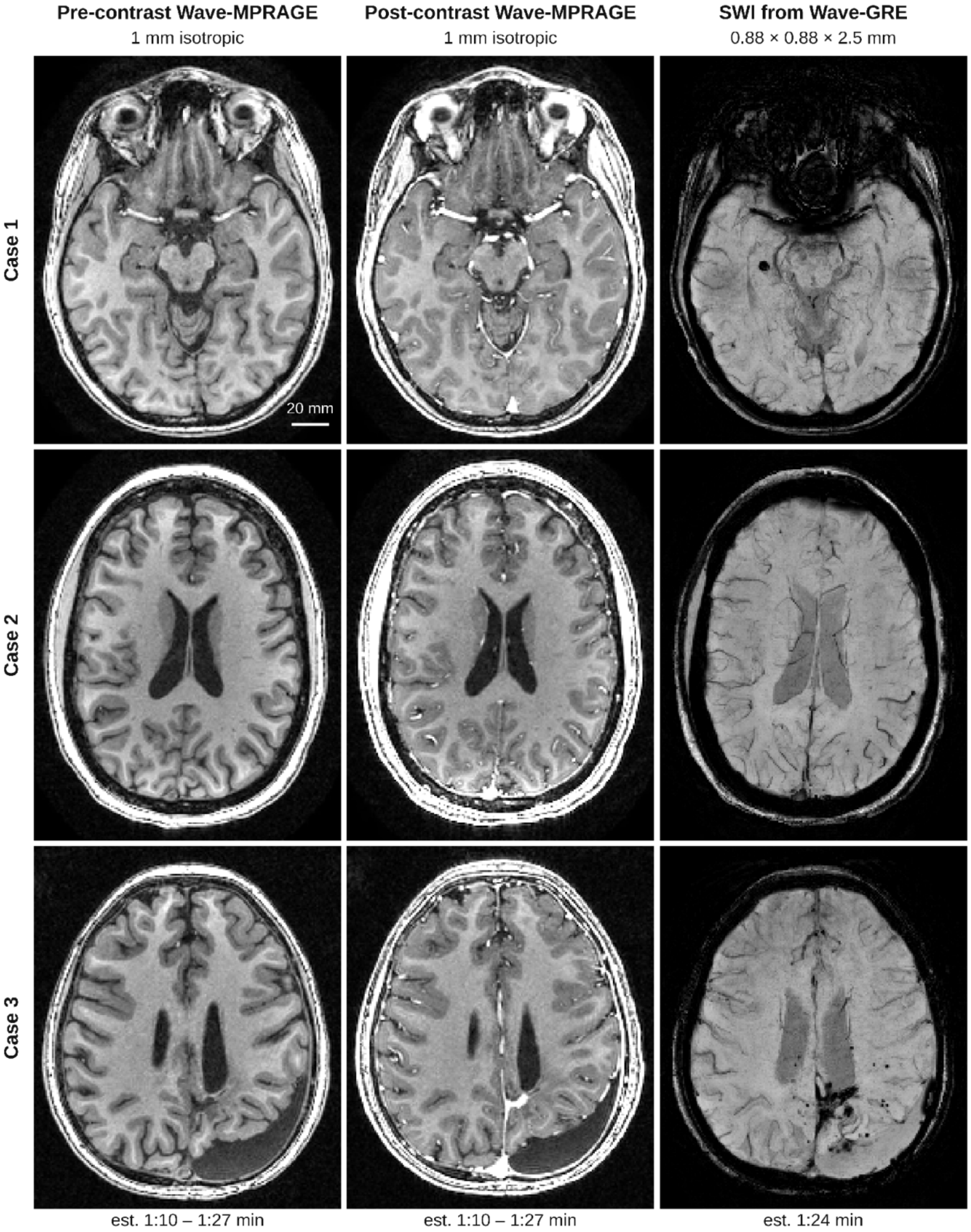

**Figure 4.** Representative clinical multi-contrast Open-wave examinations at 3T. Rows show three clinical examinations with pre-contrast wave-MPRAGE, post-contrast wave-MPRAGE, and SWI derived from wave-GRE. Images acquired at $R = 3$ were retrospectively undersampled to $R = 3 \times 3$. Displayed times are estimated prospective acquisition times at the corresponding acceleration. For Case 1, the anterior facial region was cropped for de-identification. Scale bar: 20 mm. Patient right on image left.

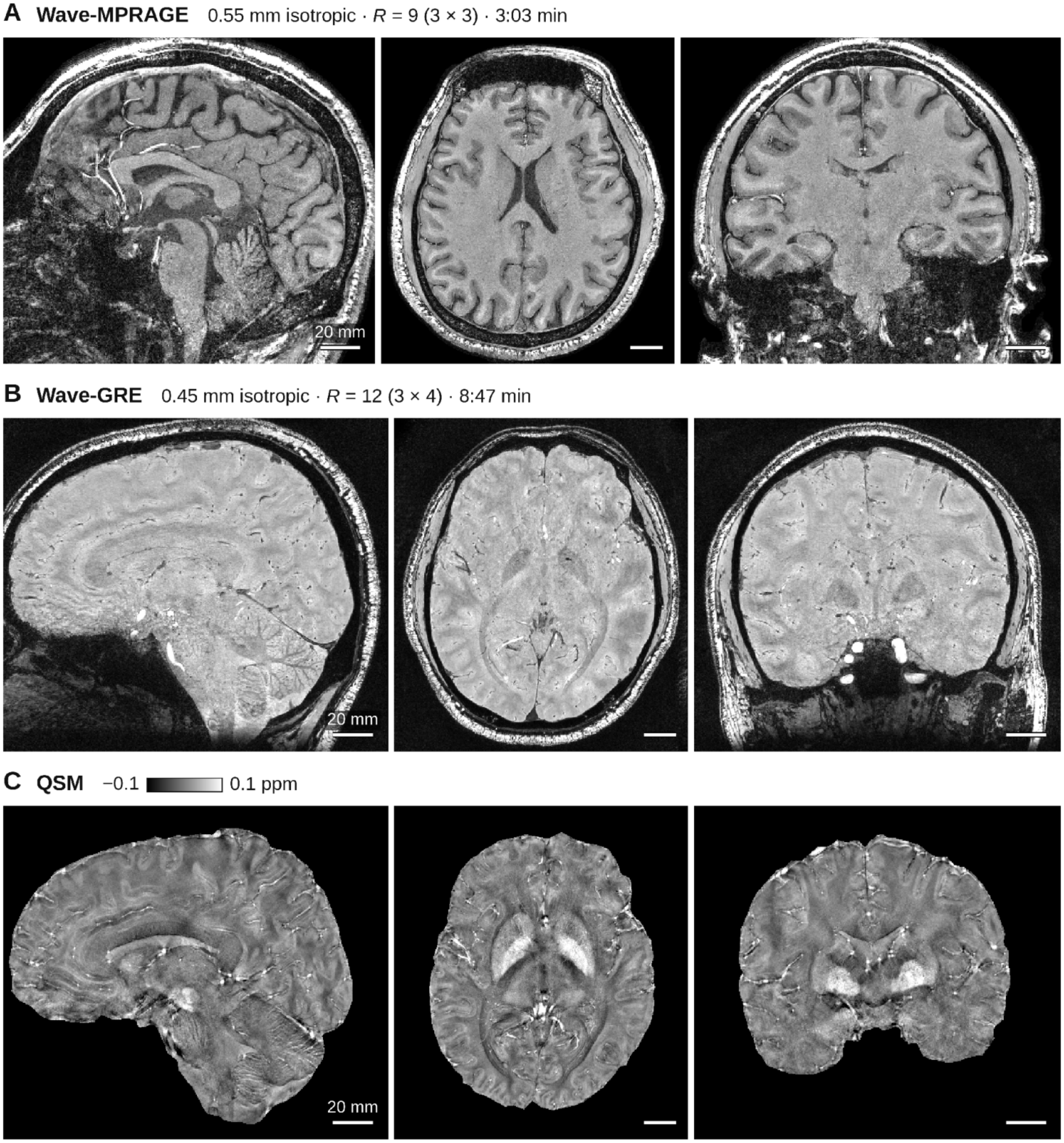

**Figure 5.** High-resolution Open-wave imaging at 7T. (A) wave-MPRAGE at 0.55-mm isotropic resolution, R = 9, acquired in 3:03 min. (B) Full-FOV dual-echo wave-GRE magnitude at 0.45-mm isotropic resolution, R = 12, acquired in 8:47 min. (C) QSM derived from the GRE acquisition in B and displayed within the QSM brain mask.

# Supplementary Figure Captions

**Figure S1. Open-wave acquisition and reconstruction framework.** (A) Each Pulseq sequence contains the imaging acquisition and an integrated calibration module. Wave-off/wave-on projections are used for PSF calibration and ACS data for coil-sensitivity estimation. (B) The calibrated PSF, coil sensitivities, and undersampled wave-encoded k-space enter the common wave-SENSE reconstruction. For the 3D sequences, the encoding operator comprises coil sensitivities $S$, the readout Fourier transform $F_x$, the wave PSF $P$, the phase-encoding Fourier transform $F_{yz}$, and the sampling mask $M$. For SMS-TSE, the signal is summed over bands $b$, each with band-specific sensitivities $S_b$, PSF $P_b$, and blipped-CAIPI phase $D_b$. $y$ denotes the measured undersampled k-space, $\psi$ the wavelet transform, and $\lambda$the regularization weight.

**Figure S2. Wave-MPRAGE sampling.** (A) Segmented $k_y$-$k_z$ ordering for the representative R = 12 protocol with a prescribed ETL of 256, centering $k_z = 0$ near TI. (B) Echo-train composition and scan time across the evaluated MPRAGE protocols.

**Figure S3. Full flow compensation in wave-GRE.** (A) Dual-echo wave-GRE sequence with first-order flow compensation on all three gradient axes. (B) First-gradient-moment trajectories showing the zero-moment condition at both echo centers for all encoding steps. (C) Residual first moments for an example protocol. (D) Matched dual-echo in-vivo acquisitions without and with flow compensation. Without compensation, periodic arterial replicas appear along the readout at both echoes. Their measured spacing of 8.6-9.0 mm agrees with the expected 8.8-mm wave period. Flow compensation suppresses these arterial replicas. Scale bars: 20 mm and 5 mm.

**Figure S4. Slice and readout encoding in wave-SMS-TSE.** (A) Simultaneous multiband excitation/refocusing of bands separated by $\Delta z$. (B) Blipped-CAIPI phase modulation produces a relative shift of FOV/($2R_y$) between the bands. (C) Sinusoidal wave gradients during the readout provide additional position-dependent encoding of the simultaneously excited bands.

**Figure S5. PSF coefficient post-processing.** (A) Local smoothing and the optional wave-gradient imperfection model applied to the fitted PSF coefficients. The model uses the sine-plus-linear form $Asin(\omega k_x + \phi) + C_1 k_x + C_2$. (B) Representative clinical calibration showing the per-sample coefficient estimates, locally smoothed trajectories, model fit, and automatically selected model-fit interval.

**Figure S6. Effect of optional wavelet regularization.** MPRAGE (A) and GRE (B) at R = 12 and SMS-TSE (C) at R = 8 are shown without and with wavelet L1 regularization for Cartesian and wave encoding. Each image is paired with absolute error to the corresponding fully sampled reference and NRMSE/SSIM. The plots show both metrics versus regularization weight $\lambda$, with the lowest-NRMSE weight indicated.

**Figure S7. Prospective highly accelerated Open-wave imaging at 3T.** Representative images are shown for wave-MPRAGE at R = 12, flow-compensated wave-GRE at R = 12, and wave-SMS-TSE at R = 8. Header times report total sequence durations including integrated calibration (0:50, 1:01, and 1:19 min, respectively).

**Figure S8. ROVir suppression of wave-encoding artifacts from out-of-FOV shoulder signals.** (A) Full-readout calibration image showing the prescribed FOV, brain signal region, and shoulder interference regions. (B,C) The wave-MPRAGE data from Case 2 of Fig. 4 reconstructed with 24 SVD-based compressed coils or 24 ROVir virtual coils. Lower panels show the inferior region at 8-fold display gain. ROVir suppresses the wave-encoding artifacts arising from out-of-FOV shoulder signals. (D) Brain-signal retention and residual interference and artifact signal versus the number of retained ROVir coils. Dashed lines indicate the 24-coil SVD-based references. With 24 ROVir coils, brain signal is retained at 0.94 of the SVD reference, while interference-region signal decreases from 0.17 to 0.03 of brain signal and artifact signal from 0.015 to below 0.001.

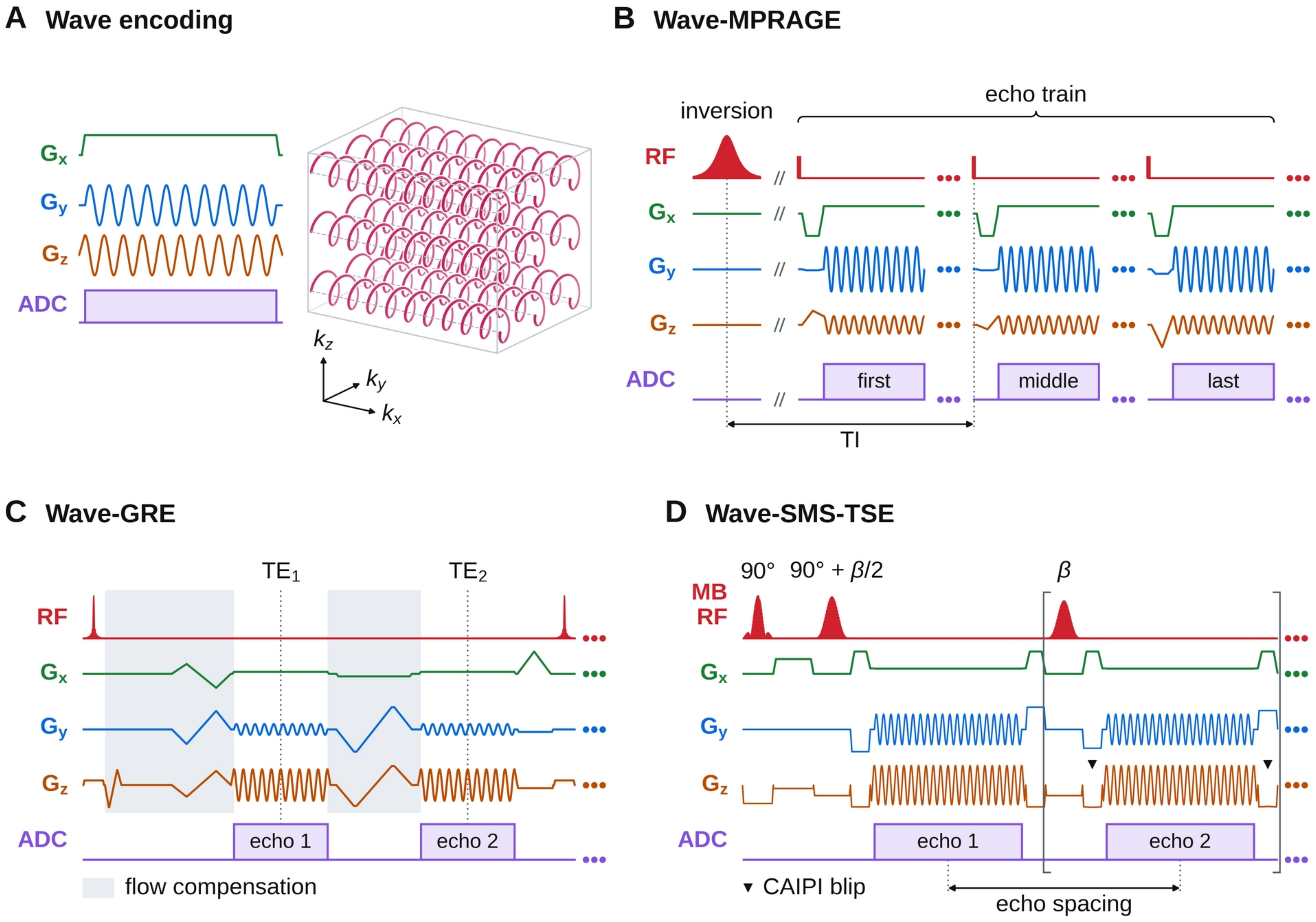

A Wave encoding
$G_x$
$G_y$
$G_z$
ADC
$k_z$
$k_y$
$k_x$
B Wave-MPRAGE
inversion
echo train
RF
$G_x$
$G_y$
$G_z$
ADC
first
middle
last
TI
C Wave-GRE
$TE_1$
$TE_2$
RF
$G_x$
$G_y$
$G_z$
ADC
echo 1
echo 2
flow compensation
D Wave-SMS-TSE
90°
90° + $\beta$/2
$\beta$
MB RF
$G_x$
$G_y$
$G_z$
ADC
echo 1
echo 2
▼ CAIPI blip
echo spacing

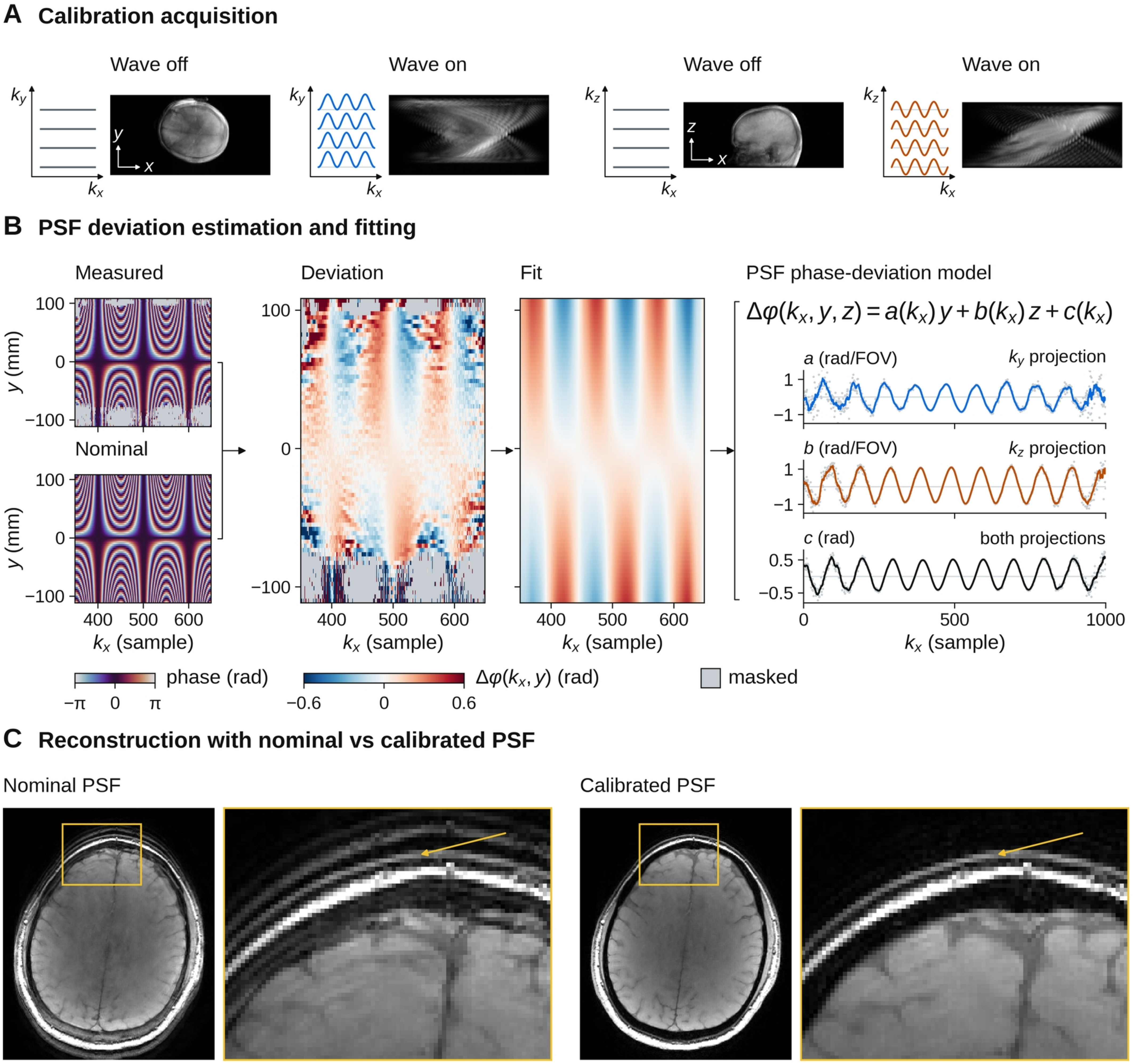

A Calibration acquisition
Wave off
$k_y$
$k_x$
y
x
Wave on
$k_y$
$k_x$
Wave off
$k_z$
$k_x$
z
x
Wave on
$k_z$
$k_x$
B PSF deviation estimation and fitting
Measured
y (mm)
100
0
−100
Nominal
y (mm)
100
0
−100
400 500 600
$k_x$ (sample)
Deviation
100
0
−100
400 500 600
$k_x$ (sample)
Fit
400 500 600
$k_x$ (sample)
PSF phase-deviation model
$\Delta\varphi(k_x, y, z) = a(k_x)\,y + b(k_x)\,z + c(k_x)$
$a$ (rad/FOV)
$k_y$ projection
1
−1
$b$ (rad/FOV)
$k_z$ projection
1
−1
$c$ (rad)
both projections
0.5
−0.5
0 500 1000
$k_x$ (sample)
phase (rad)
−π 0 π
$\Delta\varphi(k_x, y)$ (rad)
−0.6 0 0.6
masked
C Reconstruction with nominal vs calibrated PSF
Nominal PSF
Calibrated PSF

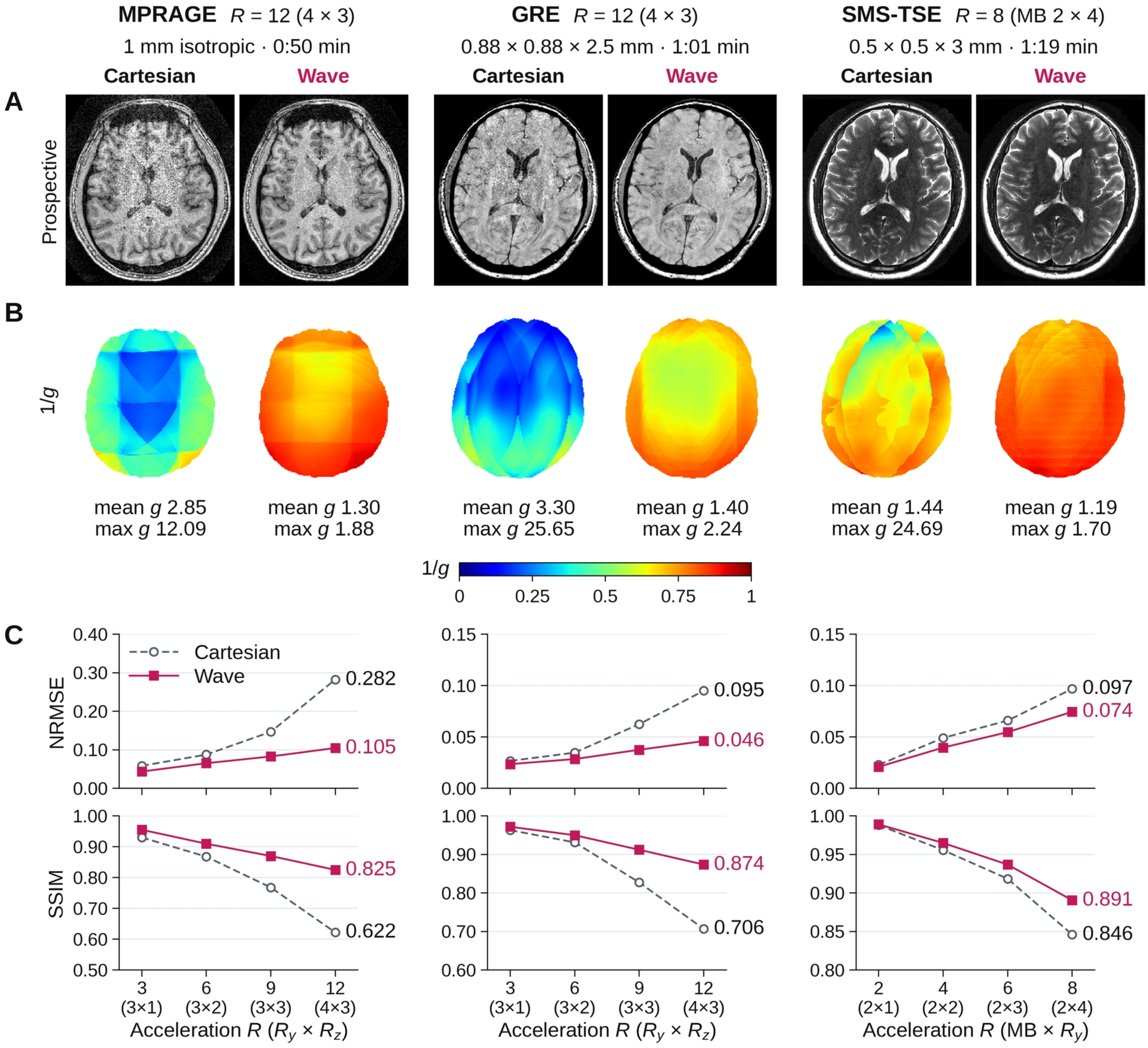

MPRAGE $R$ = 12 (4 × 3)
1 mm isotropic · 0:50 min
Cartesian
Wave
GRE $R$ = 12 (4 × 3)
0.88 × 0.88 × 2.5 mm · 1:01 min
Cartesian
Wave
SMS-TSE $R$ = 8 (MB 2 × 4)
0.5 × 0.5 × 3 mm · 1:19 min
Cartesian
Wave
A
Prospective
B
1/$g$
mean $g$ 2.85
max $g$ 12.09
mean $g$ 1.30
max $g$ 1.88
mean $g$ 3.30
max $g$ 25.65
mean $g$ 1.40
max $g$ 2.24
mean $g$ 1.44
max $g$ 24.69
mean $g$ 1.19
max $g$ 1.70
1/$g$
0 0.25 0.5 0.75 1
C
NRMSE
0.40 0.30 0.20 0.10 0.00
Cartesian
Wave
0.282
0.105
0.15 0.10 0.05 0.00
0.095
0.046
0.15 0.10 0.05 0.00
0.097
0.074
SSIM
1.00 0.90 0.80 0.70 0.60 0.50
0.825
0.622
3 (3×1) 6 (3×2) 9 (3×3) 12 (4×3)
Acceleration $R$ ($R_y$ × $R_z$)
1.00 0.90 0.80 0.70 0.60
0.874
0.706
3 (3×1) 6 (3×2) 9 (3×3) 12 (4×3)
Acceleration $R$ ($R_y$ × $R_z$)
1.00 0.95 0.90 0.85 0.80
0.891
0.846
2 (2×1) 4 (2×2) 6 (2×3) 8 (2×4)
Acceleration $R$ (MB × $R_y$)

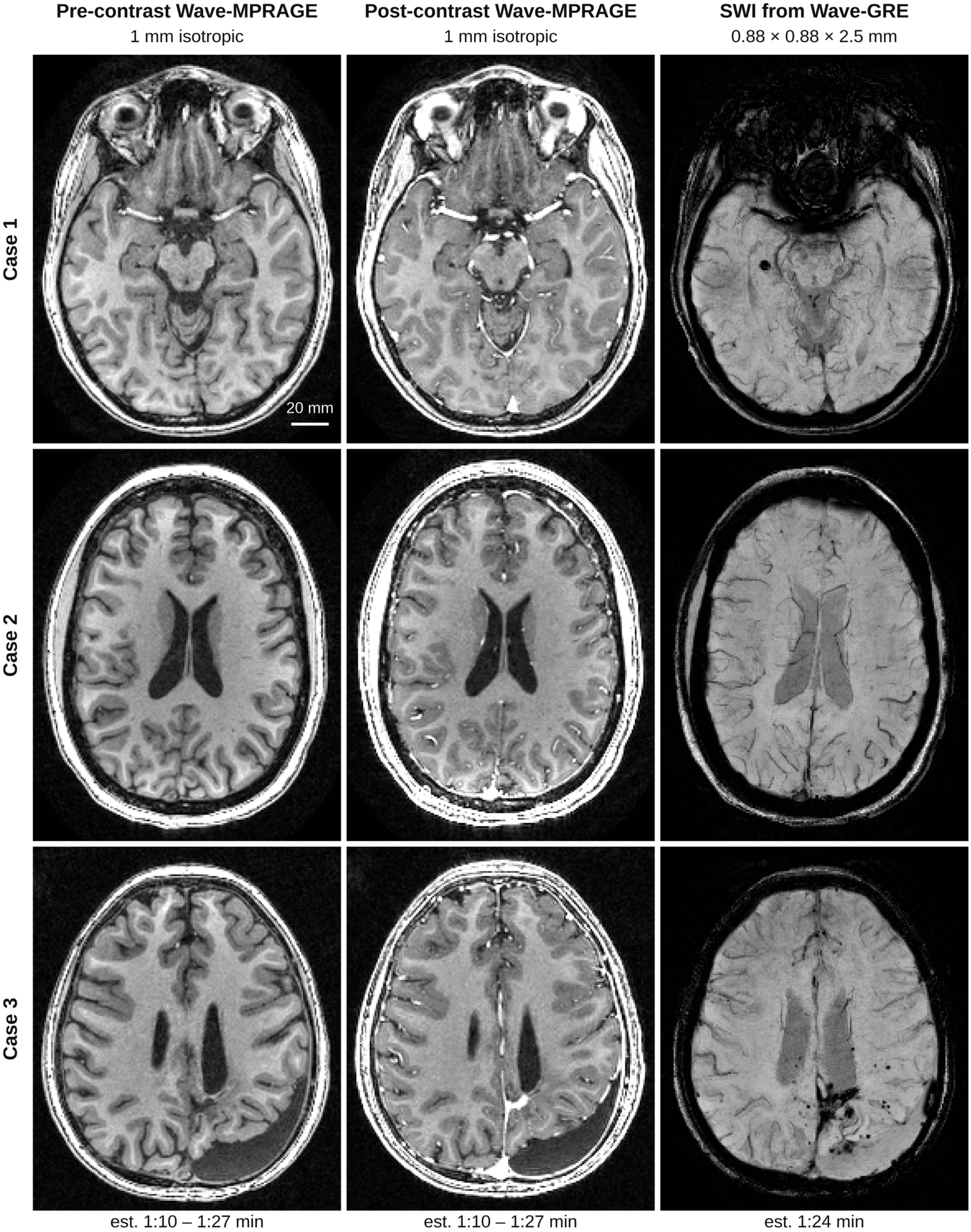

Pre-contrast Wave-MPRAGE
1 mm isotropic
Post-contrast Wave-MPRAGE
1 mm isotropic
SWI from Wave-GRE
0.88 × 0.88 × 2.5 mm
Case 1
20 mm
Case 2
Case 3
est. 1:10 – 1:27 min
est. 1:10 – 1:27 min
est. 1:24 min

**A** **Wave-MPRAGE** 0.55 mm isotropic · $R = 9$ (3 × 3) · 3:03 min

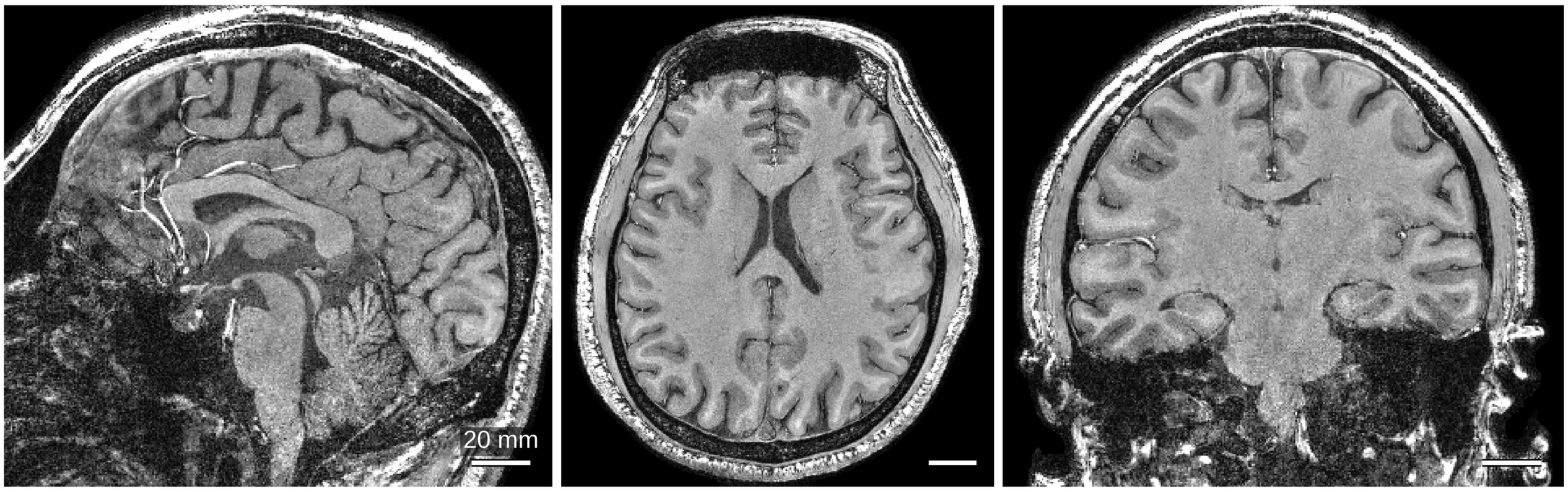

**B** **Wave-GRE** 0.45 mm isotropic · $R = 12$ (3 × 4) · 8:47 min

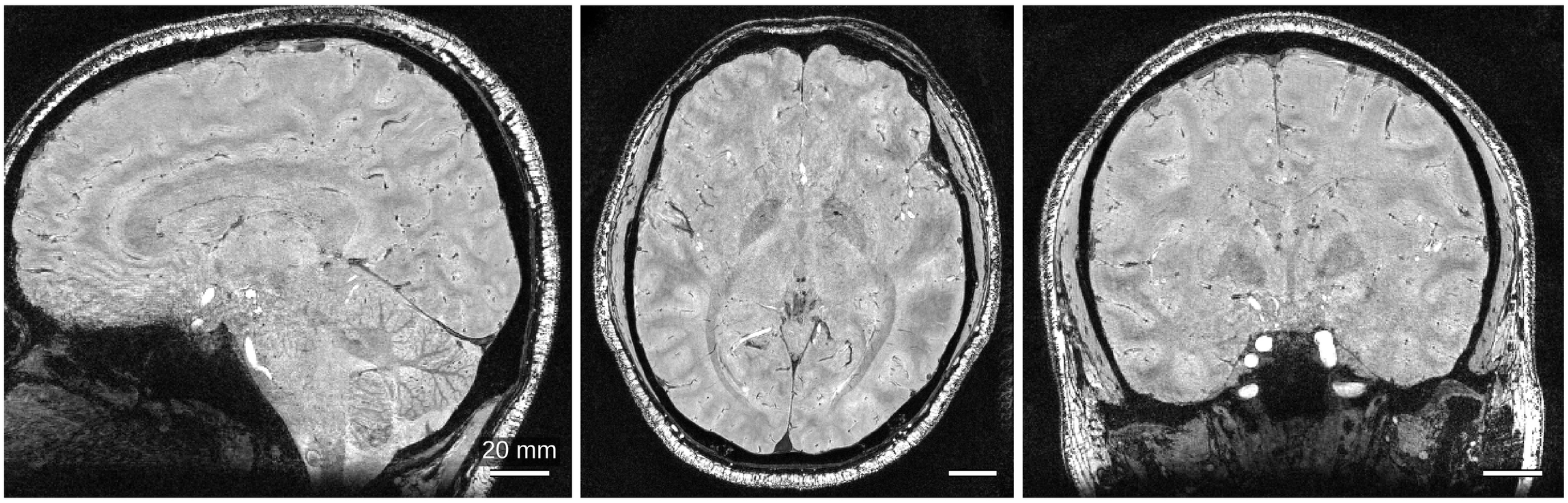

**C** **QSM** −0.1 to 0.1 ppm

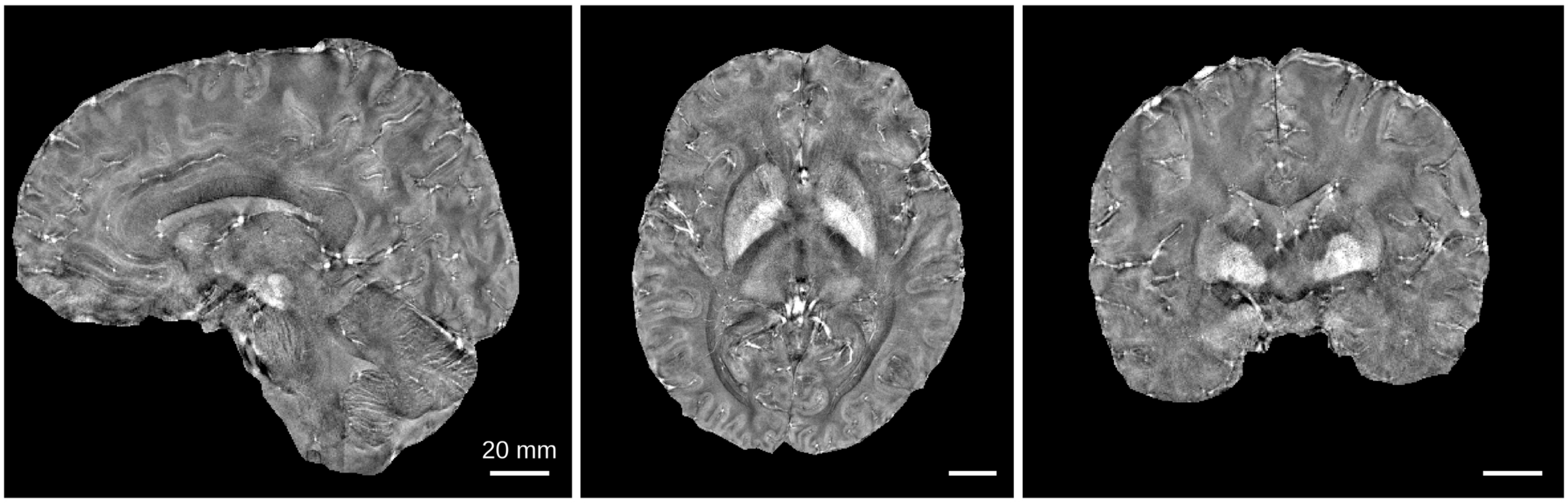

# Supporting Information

## Open-wave: open-source wave-CAIPI for highly accelerated multi-contrast neuroimaging

This Supporting Information provides sequence-specific implementation details and supporting analyses referenced from the main Technical Note.

## Supporting Information S1. Calibration and reconstruction data flow

The Open-wave acquisition and reconstruction framework described in the main text is summarized in Fig. S1. Each generated sequence contains the imaging acquisition and an integrated calibration module. The calibration provides two data types with distinct roles: wave-off/wave-on projection pairs for the two wave-gradient axes are used for point-spread function (PSF) estimation, whereas the autocalibration signal (ACS) block is used for coil-sensitivity estimation. The calibrated PSF and sensitivity maps are then combined with the undersampled imaging k-space in the common wave-SENSE reconstruction, which extends sensitivity encoding (SENSE) to include the wave PSF.

## Supporting Information S2. Wave-MPRAGE sampling and echo-train preservation

Wave-magnetization-prepared rapid gradient echo (wave-MPRAGE) uses a segmented $k_y$-$k_z$ ordering adapted from the MPRAGE reordering strategy described by Polak et al. [2]. Given a user-specified echo-train length (ETL), the ordering distributes the undersampled $k_y$-$k_z$ locations across inversion cycles while placing the central k-space region near the prescribed inversion time (TI). For the representative 3T $R_y \times R_z = 4 \times 3$ protocol, $N_y = 220$ and $N_z = 192$ yield 55 sampled $k_y$ lines and 64 sampled $k_z$ positions. With a prescribed ETL of 256, each inversion traverses four neighboring sampled $k_y$ lines across the 64 sampled $k_z$ positions, giving $4 \times 64 = 256$ acquired echoes. Figure S2A illustrates this representative ordering, and Fig. S2B summarizes the echo-train composition across the evaluated protocols.

## Supporting Information S3. Full flow compensation in Wave-GRE

### S3.1 Methods

The multi-echo wave-gradient-recalled echo (wave-GRE) implementation supports full first-order flow compensation along all three encoding axes: readout, phase encoding, and partition encoding. The moment calculation includes contributions from the readout gradients, conventional phase- and partition-encoding gradients, and sinusoidal wave gradients. Compensation modules preserve the desired zeroth-order encoding moments while nulling the first gradient moment at each echo center. Figure S3 illustrates the dual-echo case. For a gradient waveform $G(t)$, the first moment about an echo time TE is

$$M_1(\mathrm{TE}) = \int G(t)(t - \mathrm{TE})dt \tag{S1}$$

and the design targets $M_{1,x}(\mathrm{TE}_n) = M_{1,y}(\mathrm{TE}_n) = M_{1,z}(\mathrm{TE}_n) = 0$ at every echo n. Figure S3A,B illustrate the sequence design and first-moment conditions, including the flow-compensation modules.

### S3.2 Results and Discussion

Figure S3C verifies the design for one representative 3T dual-echo protocol ($\mathrm{TE}_1/\mathrm{TE}_2/\mathrm{TR}$ = 10/20/25.18 ms, flip angle $15°$). Across all evaluated encoding steps, the maximum residual first moment at the echo centers was $\leq 1.0 \times 10^{-3} mT/m \cdot ms^2$. Figure S3D shows a separate matched dual-echo in-vivo comparison acquired with and without flow compensation. Without flow compensation, flowing arterial signals generated periodic replicas along the wave readout at both echoes. Replica displacements measured from the displayed arteries were approximately 8.6-9.0 mm, consistent with the 8.8-mm spacing expected from 10 wave cycles at 0.88-mm readout sampling. Flow compensation suppressed these replicas and preserved compact arterial signals at both echoes.

## Supporting Information S4. Slice and readout encoding in Wave-SMS-TSE

Wave-simultaneous-multislice turbo spin echo (wave-SMS-TSE) combines simultaneous multiband excitation/refocusing, blipped-CAIPI phase modulation, and wave readout encoding (Fig. S4). For two simultaneously excited bands separated by $\Delta z$, alternating slice-axis blips impose relative phases of $\pi$ and 0 on successive acquired ky lines, producing a relative shift of $\mathrm{FOV}/(2R_y)$ along the phase-encoding direction. The wave gradients then provide additional position-dependent encoding through the phase-encoding and slice coordinates. The refocusing train is represented generally as $90° \rightarrow (90° + \beta/2) \rightarrow \beta \rightarrow \beta \rightarrow \cdots$, following the low-refocusing-angle rapid acquisition with relaxation enhancement (RARE) preparation described by Hennig and Scheffler [11].

In the representative 3T protocol used in this Technical Note, 50 3-mm slices were arranged into 25 multiband factor 2 (MB2) slice groups and combined with $R_y = 4$ in-plane acceleration for a total acceleration of 8. Acquisition-specific parameters are listed in Table S1.

## Supporting Information S5. Details of PSF calibration

### S5.1 Methods

For the wave gradients $G_q(t), q \in \{y, z\}$, the integrated wave moments during readout are given by

$$P_q(t) = \gamma \mathrm{FOV}_q \int_0^t G_q(\tau) d\tau \tag{S2}$$

where $y = y_{\mathrm{phys}}/\mathrm{FOV}_y$ and $z = z_{\mathrm{phys}}/\mathrm{FOV}_z$ are the normalized spatial coordinates. Using the acquired readout trajectory to reparametrize the wave moments as $P_q(k_x) = P_q[t(k_x)]$, the nominal wave PSF is expressed as

$$PSF(k_x, y, z) = e^{-i2\pi\left(P_y(k_x)y + P_z(k_x)z\right)} \tag{S3}$$

Deviations of the executed wave encoding from the nominal encoding are modeled by a residual phase with first-order spatial dependence:

$$\Delta\varphi(k_x, y, z) = a(k_x)y + b(k_x)z + c(k_x) \tag{S4}$$

where $a(k_x)$ and $b(k_x)$ represent deviations in the spatial phase slopes along $y$ and $z$, respectively, and $c(k_x)$ describes a spatially independent phase offset.

The coefficients were estimated from paired wave-on and wave-off projections through fitting the measured phase deviations along the $y$- and $z$- projections at each $k_x$. Samples $\Delta\varphi(k_x, y, z)$ with large local circular phase variance, defined as $1 - |\langle e^{i\Delta\varphi} \rangle|$ over five neighboring spatial positions along each projection, were excluded from the spatial fit.

The resulting coefficient trajectories were either locally smoothed using a 9-sample moving average or fitted to a wave-gradient imperfection model of the form

$$A \sin(\omega k_x + \phi) + C_1 k_x + C_2 \tag{S5}$$

The sinusoidal component is motivated by amplitude and timing errors in the wave gradients. For an amplitude scaling $\epsilon_q$ and a small timing offset $\delta_q$, the deviation in the integrated wave moment can be approximated as

$$\begin{aligned} \Delta P_q(t) &= \epsilon_q P_q(t - \delta_q) - P_q(t) \\ &\approx (\epsilon_q - 1) P_q(t) - \frac{\epsilon_q \delta_q d P_q(t)}{dt} \end{aligned} \tag{S6}$$

For sinusoidal wave gradients, this expression consists of a sinusoidal component and a constant, motivating the sinusoidal dependence on $k_x$ under a constant readout gradient. The additional linear and constant terms accommodate slowly varying phase errors, including low-order eddy-current effects and residual phase offsets. The same functional form was used to model the spatially independent coefficient $c(k_x)$.

The model was fitted over an automatically selected readout interval containing reliable coefficient estimates and evaluated across the full readout. The post-processed coefficient trajectories were used to construct $\Delta\varphi(k_x, y, z)$ and correct the nominal PSF. The wave-gradient imperfection model was used for all 3T volunteer and clinical scans. Local smoothing was retained for the 7T MPRAGE/GRE data, where it better followed the measured coefficient trajectories.

## S5.2 Results and Discussion

Figure S5 shows both post-processing strategies in a representative clinical wave-GRE calibration. Over the automatically selected model-fit interval, the wave-gradient imperfection model follows the dominant periodic coefficient variation while reducing sample-to-sample fluctuations. Local smoothing retains additional nonperiodic structure, particularly near the readout edges. The model fit is therefore useful when the wave-periodic component dominates but is not assumed to be universally preferable.

Transient behavior at wave onset or offset, nonlinear response, cross-axis coupling, sequence-history-dependent eddy currents, or other nonperiodic perturbations can produce genuine coefficient structure that is not represented by the sine-plus-linear model and may favor local smoothing. Motion between paired calibration projections or temporal changes in system response can make the calibration unrepresentative of the imaging data regardless of the post-processing strategy.

# Supporting Information S6. Optional wavelet regularization

## S6.1 Methods

The primary controlled comparison in Fig. 3 uses unregularized reconstruction so that differences between Cartesian and wave encoding are not confounded by regularization-parameter selection. The released reconstruction additionally supports wavelet L1 regularization. Figure S6 compares unregularized and regularized Cartesian and wave reconstructions at the highest tested acceleration for MPRAGE and GRE ($R = 12$) and SMS-TSE ($R = 8$).

For MPRAGE and GRE, the fully sampled acquisition of each encoding was synthetically undersampled to the target acceleration and reconstructed over a sweep of regularization weights. Normalized root-mean-square error (NRMSE) was evaluated against the fully sampled reconstruction from that same acquisition. For SMS-TSE, MB2 undersampling was synthesized from a fully sampled single-band acquisition and evaluated analogously. This design provides a reference on the same acquisition grid and avoids registration- or resampling-dependent error in the NRMSE used for parameter selection. For each sequence and encoding, the regularization weight that minimized NRMSE was selected. The selected weights were $\lambda = 0.001$ and 0.05 for Cartesian and wave MPRAGE, $\lambda = 0.0003$ and 0.015 for Cartesian and wave GRE, and $\lambda = 0.002$ and 0.03 for Cartesian and wave SMS-TSE. Under the reconstruction scaling used for the prospective SMS-TSE dataset, the wave weight corresponds to $\lambda = 0.02705$.

### S6.2 Results and Discussion

Regularization reduced reconstruction error for both encodings while preserving the wave-encoding advantage. For MPRAGE, NRMSE decreased from 0.282 to 0.106 for Cartesian and from 0.105 to 0.074 for wave encoding. For GRE, NRMSE decreased from 0.095 to 0.060 for Cartesian and from 0.046 to 0.039 for wave encoding. For SMS-TSE, NRMSE decreased from 0.097 to 0.066 for Cartesian and from 0.074 to 0.057 for wave encoding. The corresponding structural similarity index (SSIM) values also increased for both encodings (Fig. S6). These results indicate that regularization complements, rather than accounts for, the encoding advantage observed in the unregularized comparison in Fig. 3.

## Supporting Information S7. Prospective high-acceleration imaging at 3T

Figure S7 provides multiple-view or multiple-slice examples of prospectively accelerated wave-MPRAGE, wave-GRE, and wave-SMS-TSE, with acquisition parameters specified in Table S1. Images were reconstructed using fixed wavelet L1 regularization weights of 0.05, 0.015, and 0.02705 for MPRAGE, GRE, and SMS-TSE, respectively, derived from the regularization-parameter sweeps described in Supporting Information S6.

## Supporting Information S8. ROVir suppression of out-of-FOV interference

### S8.1 Methods

The reconstruction supports region-optimized virtual (ROVir) coils [10], which use sensor-domain beamforming to retain sensitivity in a designated signal region while suppressing a designated interference region. In Open-wave, ROVir weights are estimated after noise pre-whitening from signal and interference regions defined on the calibration data, after which a selected subset of virtual coils is retained for wave-encoded reconstruction. The intended application is suppression of shoulder or neck signals outside the prescribed brain support that can be spread into the reconstructed FOV by wave encoding.

For Fig. S8, the wave-MPRAGE data from Case 2 of Fig. 4 were reconstructed with either 24 SVD-based compressed coils or 24 ROVir virtual coils after noise pre-whitening. The comparison was performed without regularization or a sensitivity mask so that the shoulder-derived interference remained visible and could be evaluated directly. A coil-count sweep was used to characterize the tradeoff between retained brain signal and suppression of the interference signal region and its resulting wave-spreading artifacts.

### S8.2 Results and Discussion

The full oversampled calibration image in Fig. S8A shows shoulder signals extending beyond the prescribed FOV. With 24 SVD-based compressed coils, this out-of-FOV signal produced wave-encoding artifacts within the reconstructed FOV (Fig. S8B), which were suppressed by ROVir (Fig. S8C). At 24 ROVir coils, the median brain signal was 0.94 of the SVD-based compression reference, the mean interference-region signal decreased from 0.17 to 0.03 of brain signal, and the artifact signal decreased from 0.015 to below 0.001. The coil-count sweep in Fig. S8D showed increasing brain-signal retention as more virtual coils were included, but shoulder interference and the associated wave-encoding artifacts returned when 48 or more of the 52 virtual coils were retained.

## Supporting References

References use the numbering of the main manuscript. Polak et al. [2] is cited for the MPRAGE reordering strategy, Kim et al. [10] for ROVir, and Hennig and Scheffler [11] for the low-refocusing-angle RARE preparation.

## Table S1. Key 3T acquisition parameters

| Parameter | Wave-MPRAGE | Wave-GRE | Wave-SMS-TSE |
| --- | --- | --- | --- |
| Resolution | 1.0 mm isotropic | $0.88 \times 0.88 \times 2.5$ $mm^3$ | $0.5 \times 0.5 \times 3.0$ $mm^3$ |
| FOV / matrix | 256 × 220 × 192 mm / 256 × 220 × 192 | 220 × 220 × 180 mm / 250 × 250 × 72 | 220 × 220 × 150 mm / 440 × 440 × 50 |
| TE | 3.81 ms | 10 / 20 ms | 107 ms |
| TI | 1100 ms | - | - |
| TR | 2500 ms | 25.18 ms | 7.5 s |
| Flip / refocusing | 7° | 15° | 90°, 165°, 150°, ... |
| Echo train length | 256 | - | 17 |
| Maximum acceleration | Ry × Rz = 4 × 3 | Ry × Rz = 4 × 3 | MB × Ry = 2 × 4 |
| wave cycles | 10 | 10 | 20 |
| wave-gradient amplitude | 10 mT/m | 10 mT/m | 7.353 mT/m |
| Readout duration | 5 ms | 5 ms | 6.6 ms |
| Readout oversampling | 4 | 4 | 3 |
| Calibration time | 15.1 s | 15.4 s | 18.70 s |
| Prospective scan time at maximum acceleration (including calibration) | 0:50 | 1:01 | 1:19 |

# Supplementary Figure Captions

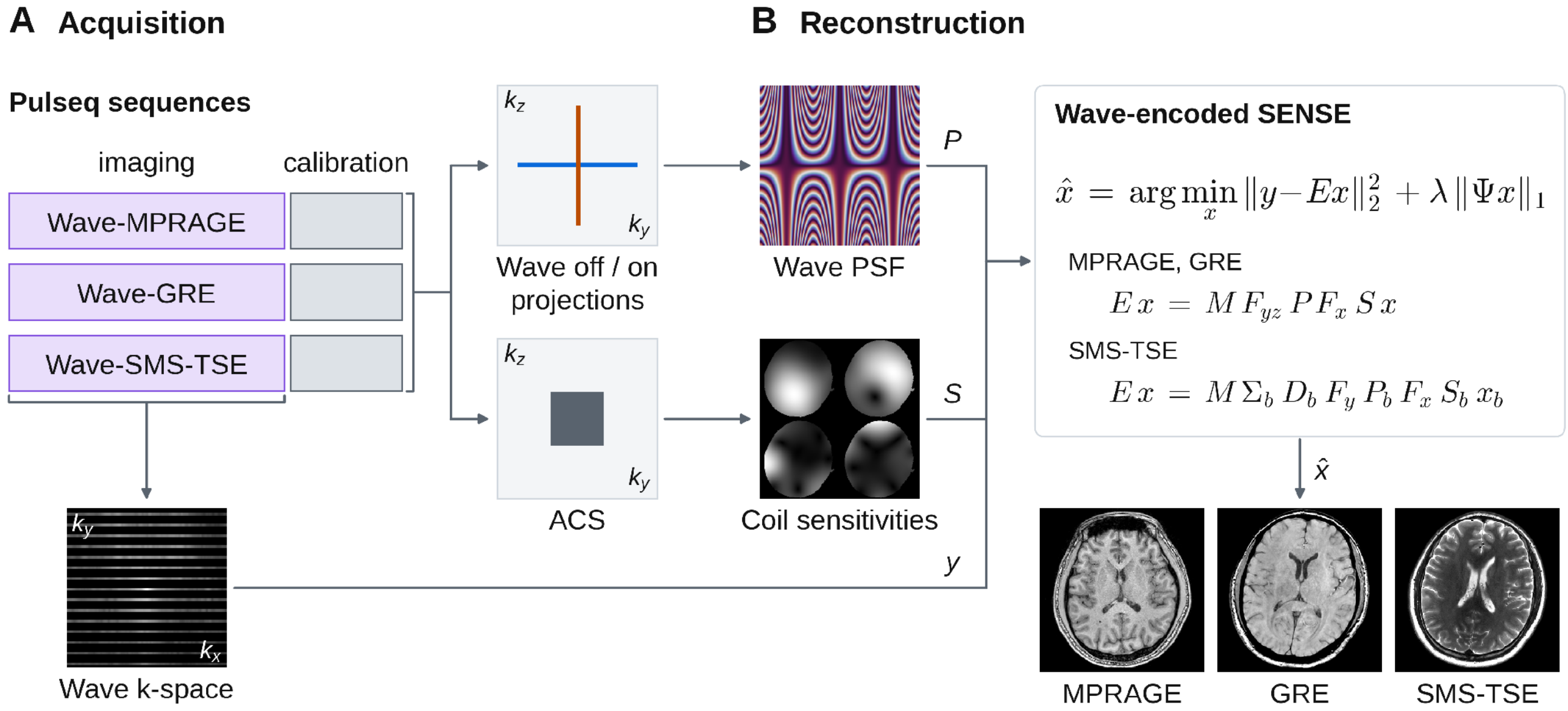

**Figure S1. Open-wave acquisition and reconstruction framework.** (A) Each Pulseq sequence contains the imaging acquisition and an integrated calibration module. Wave-off/wave-on projections are used for PSF calibration and ACS data for coil-sensitivity estimation. (B) The calibrated PSF, coil sensitivities, and undersampled wave-encoded k-space enter the common wave-SENSE reconstruction. For the 3D sequences, the encoding operator comprises coil sensitivities $S$, the readout Fourier transform $F_x$, the wave PSF $P$, the phase-encoding Fourier transform $F_{yz}$, and the sampling mask $M$. For SMS-TSE, the signal is summed over bands $b$, each with band-specific sensitivities $S_b$, PSF $P_b$, and blipped-CAIPI phase $D_b$. $y$ denotes the measured undersampled k-space, $\psi$ the wavelet transform, and $\lambda$the regularization weight.

**A** **Ordering scheme**

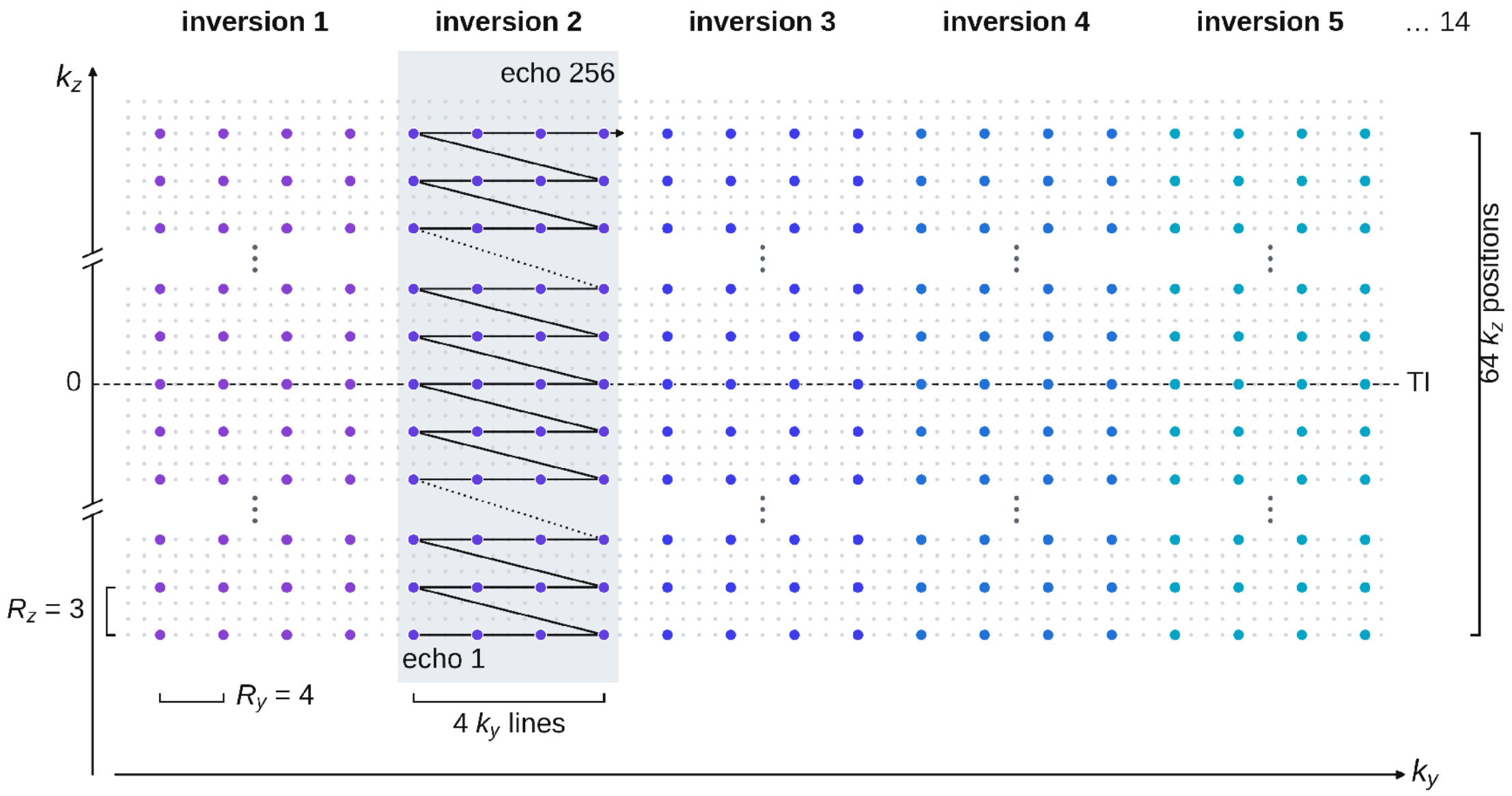

**B** **Echo-train composition of the protocols**

| $R$ ($R_y \times R_z$) | Sampled $k_y \times k_z$ | Segments per $k_y$ line × $k_z$ per segment | Segments per train × $k_z$ per segment = echoes per train | Inversions | Dummy echoes | Scan time incl. calibration (min:s) |
| --- | --- | --- | --- | --- | --- | --- |
| 1 (1 × 1) | 220 × 192 | 3 × 64 | 4 × 64 = 256 | 165 | 0 | 7:08 |
| 3 (3 × 1) | 73 × 192 | 3 × 64 | 4 × 64 = 256 | 55 | 64 | 2:33 |
| 6 (3 × 2) | 73 × 96 | 3 × 32 | 8 × 32 = 256 | 28 | 160 | 1:25 |
| 9 (3 × 3) | 73 × 64 | 1 × 64 | 4 × 64 = 256 | 19 | 192 | 1:03 |
| **12 (4 × 3)** | **55 × 64** | **1 × 64** | **4 × 64 = 256** | **14** | **64** | **0:50** |

**Figure S2. Wave-MPRAGE sampling.** (A) Segmented $k_y$-$k_z$ ordering for the representative R = 12 protocol with a prescribed ETL of 256, centering $k_z = 0$ near TI. (B) Echo-train composition and scan time across the evaluated MPRAGE protocols.

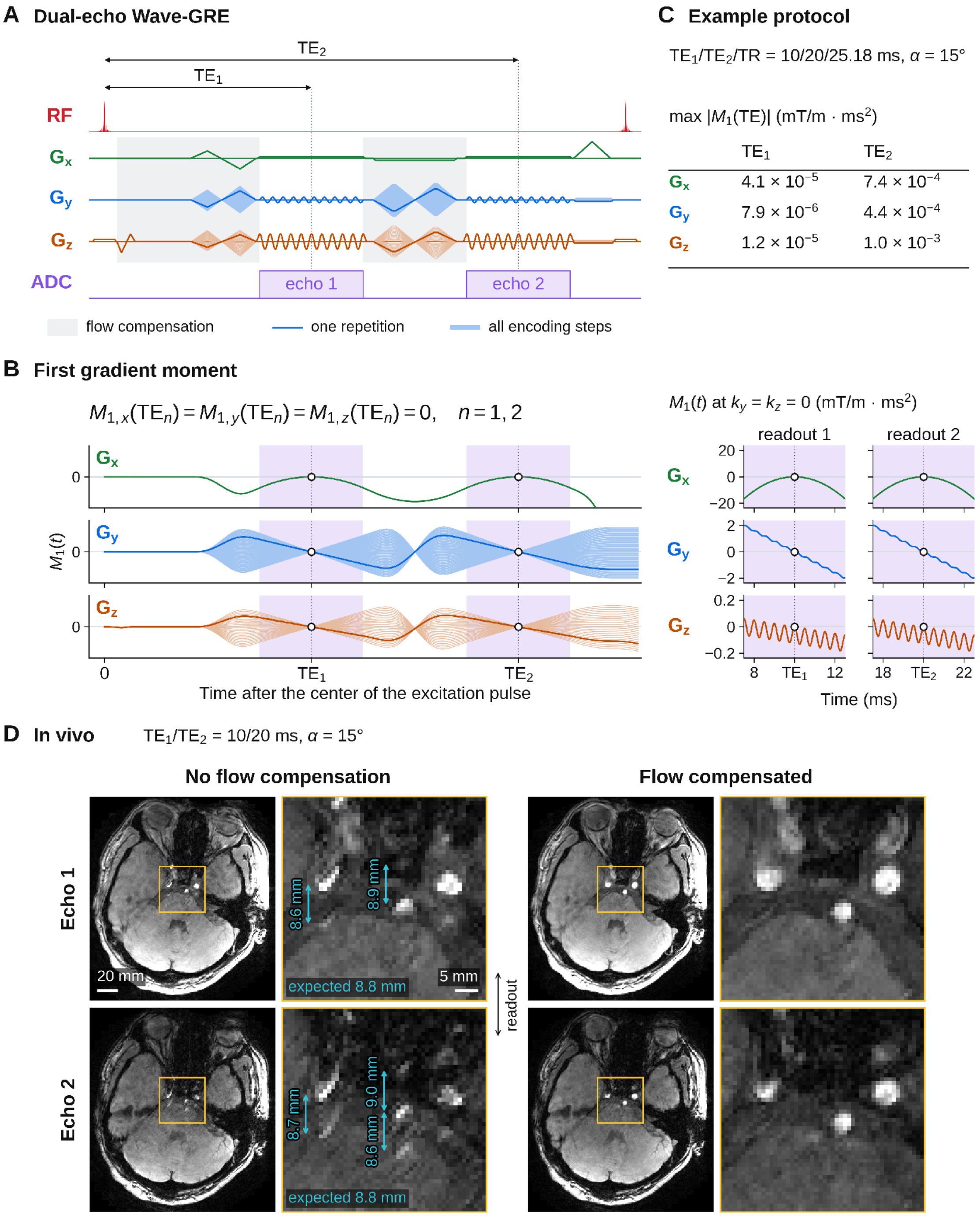

**C Example protocol**

$TE_1/TE_2/TR$ = 10/20/25.18 ms, $\alpha$ = 15°

max $|M_1(TE)|$ (mT/m · $ms^2$)

| | $TE_1$ | $TE_2$ |
|---|---|---|
| $G_x$ | $4.1 \times 10^{-5}$ | $7.4 \times 10^{-4}$ |
| $G_y$ | $7.9 \times 10^{-6}$ | $4.4 \times 10^{-4}$ |
| $G_z$ | $1.2 \times 10^{-5}$ | $1.0 \times 10^{-3}$ |

**Figure S3. Full flow compensation in wave-GRE.** (A) Dual-echo wave-GRE sequence with first-order flow compensation on all three gradient axes. (B) First-gradient-moment trajectories showing the zero-moment condition at both echo centers for all encoding steps. (C) Residual first moments for an example protocol. (D) Matched dual-echo in-vivo acquisitions without and with flow compensation. Without compensation, periodic arterial replicas appear along the readout at both echoes. Their measured spacing of 8.6-9.0 mm agrees with the expected 8.8-mm wave period. Flow compensation suppresses these arterial replicas. Scale bars: 20 mm and 5 mm.

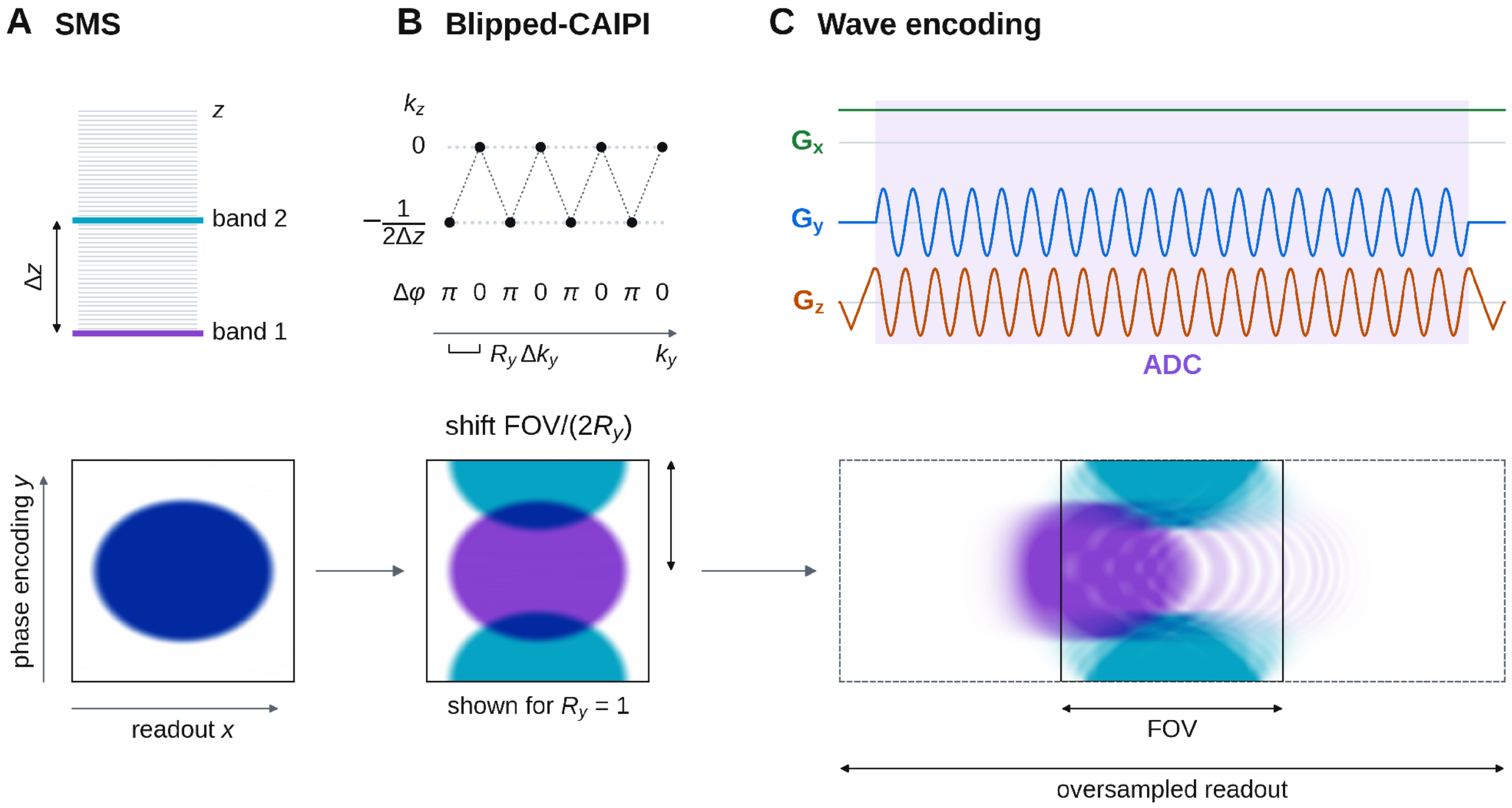

**Figure S4. Slice and readout encoding in wave-SMS-TSE.** (A) Simultaneous multiband excitation/refocusing of bands separated by $\Delta z$. (B) Blipped-CAIPI phase modulation produces a relative shift of FOV/($2R_y$) between the bands. (C) Sinusoidal wave gradients during the readout provide additional position-dependent encoding of the simultaneously excited bands.

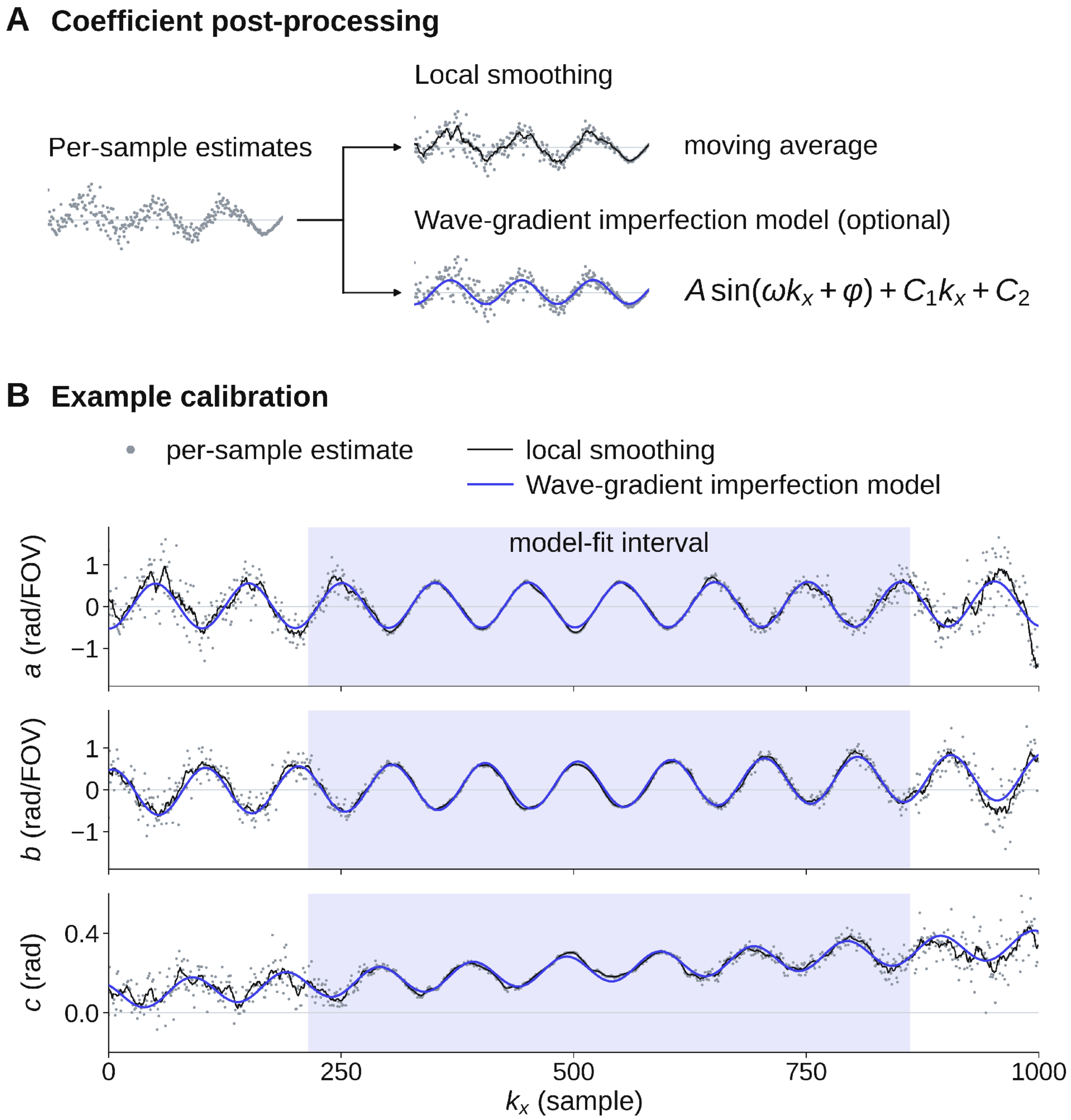

**Figure S5. PSF coefficient post-processing.** (A) Local smoothing and the optional wave-gradient imperfection model applied to the fitted PSF coefficients. The model uses the sine-plus-linear form $A \sin(\omega k_x + \phi) + C_1 k_x + C_2$. (B) Representative clinical calibration showing the per-sample coefficient estimates, locally smoothed trajectories, model fit, and automatically selected model-fit interval.

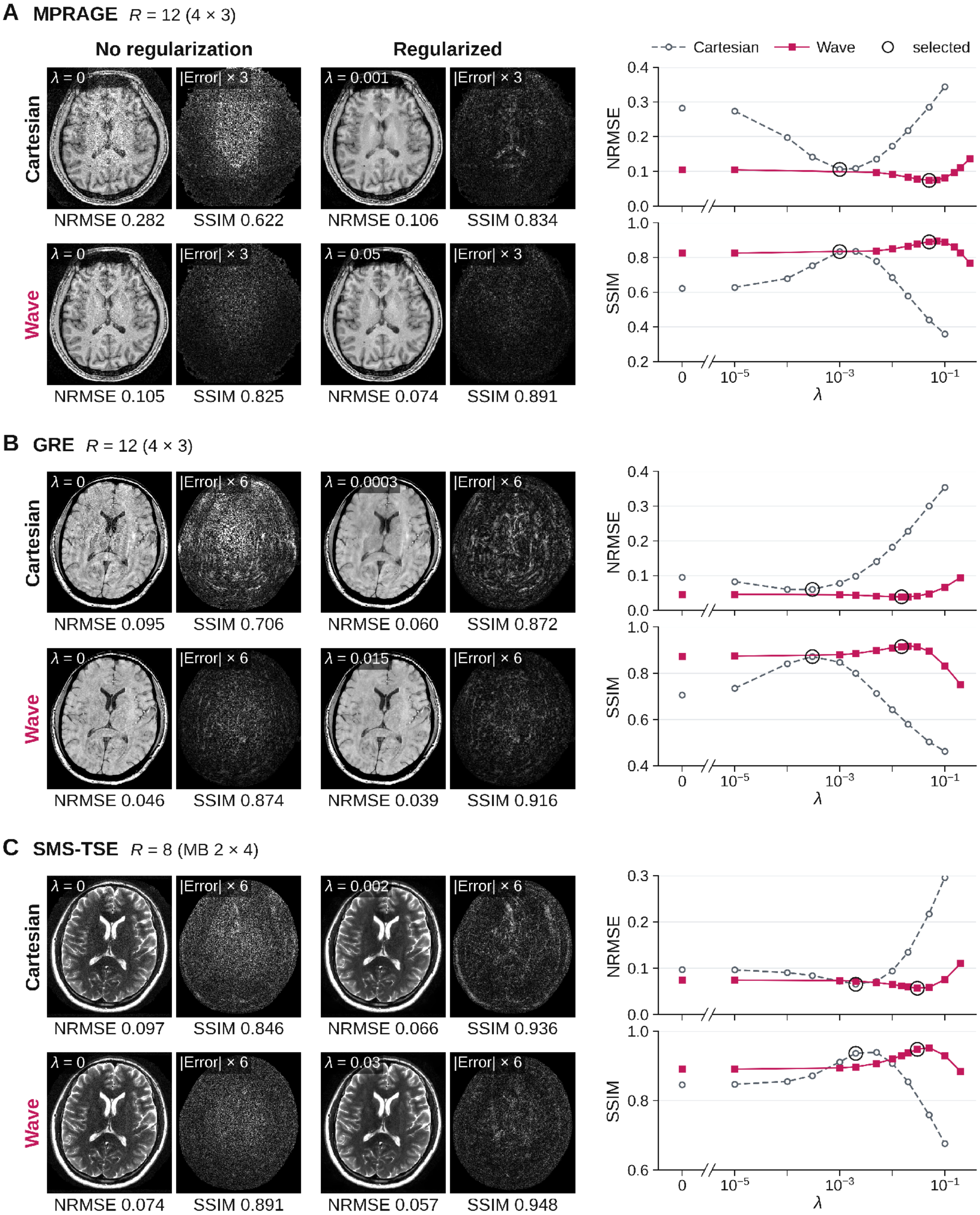

**Figure S6. Effect of optional wavelet regularization.** MPRAGE (A) and GRE (B) at R = 12 and SMS-TSE (C) at R = 8 are shown without and with wavelet L1 regularization for Cartesian and wave encoding. Each image is paired with absolute error to the corresponding fully sampled reference and NRMSE/SSIM. The plots show both metrics versus regularization weight $\lambda$, with the lowest-NRMSE weight indicated.

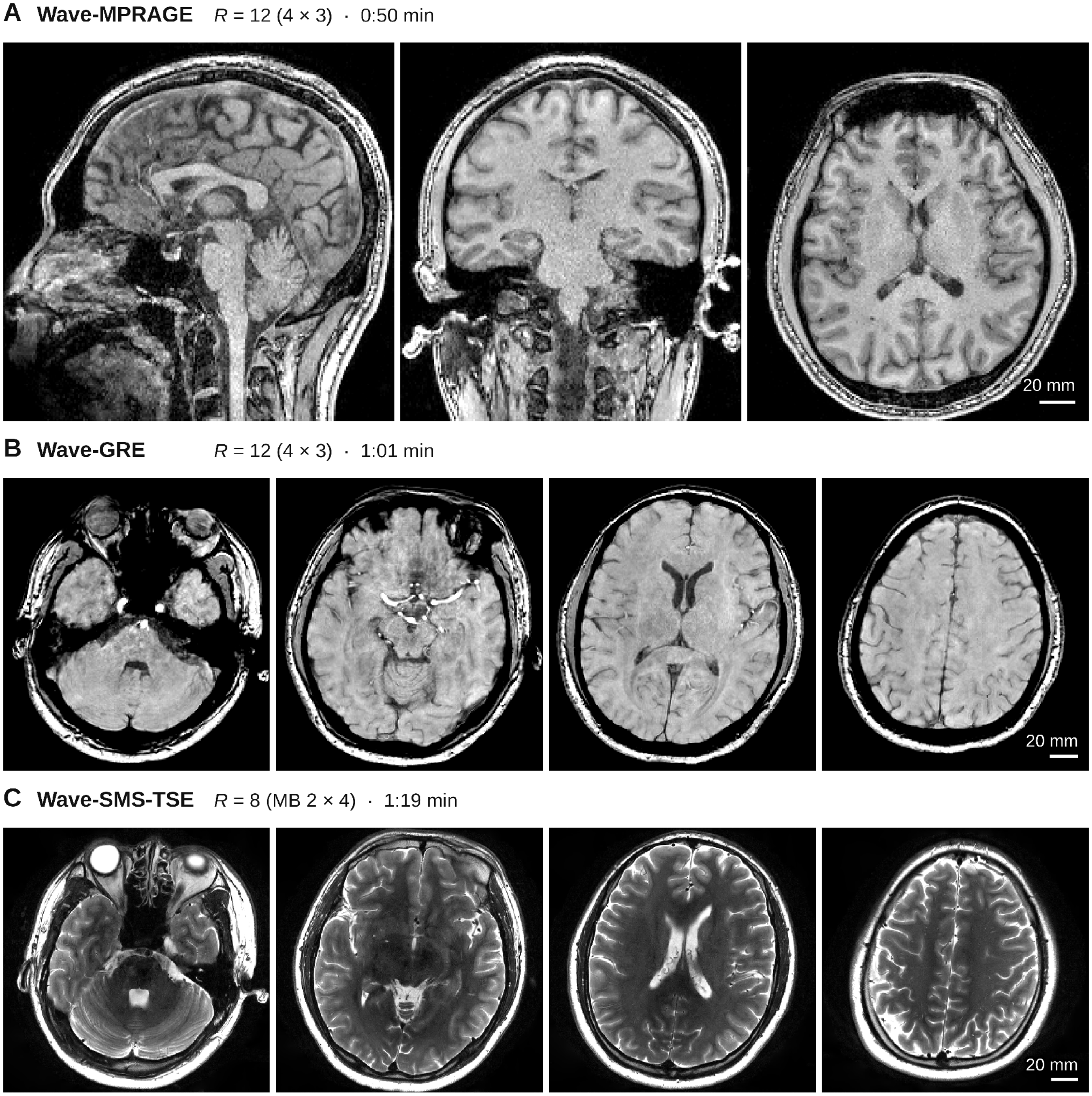

**Figure S7. Prospective highly accelerated Open-wave imaging at 3T.** Representative images are shown for wave-MPRAGE at R = 12, flow-compensated wave-GRE at R = 12, and wave-SMS-TSE at R = 8. Header times report total sequence durations including integrated calibration (0:50, 1:01, and 1:19 min, respectively).

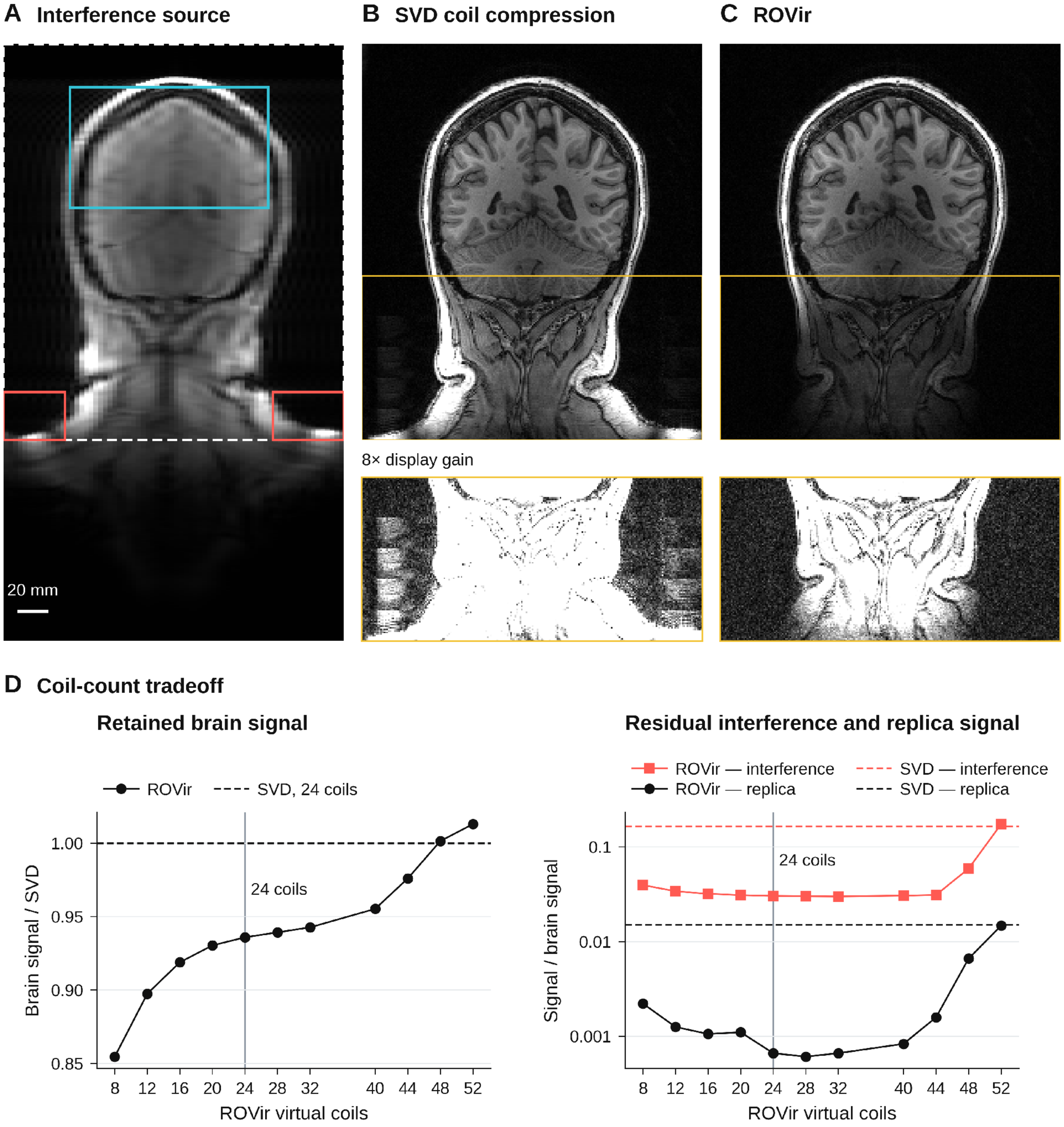

**Figure S8. ROVir suppression of wave-encoding artifacts from out-of-FOV shoulder signals.** (A) Full-readout calibration image showing the prescribed FOV, brain signal region, and shoulder interference regions. (B,C) The wave-MPRAGE data from Case 2 of Fig. 4 reconstructed with 24 SVD-based compressed coils or 24 ROVir virtual coils. Lower panels show the inferior region at 8-fold display gain. ROVir suppresses the wave-encoding artifacts arising from out-of-FOV shoulder signals. (D) Brain-signal retention and residual interference and artifact signal versus the number of retained ROVir coils. Dashed lines indicate the 24-coil SVD-based references. With 24 ROVir coils, brain signal is retained at 0.94 of the SVD reference, while interference-region signal decreases from 0.17 to 0.03 of brain signal and artifact signal from 0.015 to below 0.001.